\documentclass[11pt,a4paper]{article}

\usepackage[T1]{fontenc}
\usepackage[utf8]{inputenc}
\usepackage{lmodern}
\usepackage[margin=2.5cm]{geometry}
\usepackage{amsmath,amssymb,amsthm}
\usepackage{mathtools}
\usepackage{booktabs,tabularx,array}
\usepackage{graphicx}
\usepackage{float}
\usepackage[title,titletoc]{appendix}
\usepackage{enumitem}
\usepackage{xcolor}
\usepackage{cite}
\usepackage[colorlinks=true,linkcolor=blue!60!black,citecolor=blue!60!black,urlcolor=blue!60!black]{hyperref}
\usepackage[capitalise,nameinlink]{cleveref}

\newtheorem{proposition}{Proposition}
\newtheorem{lemma}{Lemma}
\newtheorem{corollary}{Corollary}
\theoremstyle{remark}

\newcommand{\Dc}{\mathcal{D}}
\newcommand{\Ec}{\mathcal{E}}
\newcommand{\Rc}{\mathcal{R}}
\newcommand{\Ft}{\mathbb{F}_2}
\newcommand{\ket}[1]{|#1\rangle}
\newcommand{\bra}[1]{\langle #1|}
\newcommand{\proj}[1]{|#1\rangle\langle #1|}
\newcommand{\Lb}{\bar L}
\IfFileExists{dsfont.sty}{\usepackage{dsfont}\newcommand{\id}{\mathds{1}}}{\newcommand{\id}{\mathrm{1\mkern-4.2mu l}}}
\newcommand{\Rel}[2]{D(#1\,\|\,#2)}

\title{Quantum advantage in indivisible stochastic terms}
\author{Eilon Poem-Kalogerakis\thanks{Email: \href{mailto:eilon.poem@gmail.com}{eilon.poem@gmail.com}; ORCID: \href{https://orcid.org/0000-0001-9387-9234}{0000-0001-9387-9234}}\\[4pt]
}
\date{\today}

\begin{document}
\maketitle

\begin{abstract}
According to the indivisible stochastic interpretation of quantum mechanics, a quantum system occupies a definite configuration at all times, yet its transition law over an interval need not factor through the configuration it occupies within that interval. This is possible only while no interaction carries information about the configuration out of the system, that is, registers it. The system then holds hidden configuration information, of which the outcome of the process may manifest only a part. We argue that quantum computational advantage requires manifested hidden configuration information, because of two roles it plays in a computation: it lets the outcome of a single run depend on relations among the values of a function, and it lets reversible two-body gates compute non-affine functions without registering their inputs. More precisely, advantage requires unrestricted hidden information, since each known class of classically simulable circuits corresponds to a specific restriction on it. While these conditions are still not sufficient for an advantage, the presented approach may provide a physical picture of where the power of quantum computation comes from, and of what it takes to preserve it.
\end{abstract}

% ===========================================================================
\section{Introduction}\label{sec:intro}

What gives quantum computers their power? The standard answers point to quantum parallelism~\cite{Deutsch1985}, to interference among computational paths~\cite{Cleve1998}, to entanglement~\cite{JozsaLinden2003,Vidal2003}, and to resources such as non-Clifford gates, magic states, contextuality and Kirkwood--Dirac nonpositivity~\cite{Gottesman1998,BravyiKitaev2005,Howard2014,Thio2026}. These accounts are formulated within the mathematical description, in terms of state vectors, operator algebras and complexity classes. They identify what a classically simulable computation lacks, but say little about what physically happens in the device while the computation runs, and some invite misleading pictures, such as a computer that tries all answers at once.

To address this physical side of the question, we turn to the indivisible stochastic interpretation~\cite{Barandes2023,Barandes2023b}. In it, a system occupies one definite configuration at all times and evolves stochastically. The wave function is a tool for computing transition probabilities, and quantum behaviour appears over intervals whose transition probabilities cannot be composed from those of shorter intervals; such dynamics are called indivisible. Indivisibility is possible only as long as nothing registers the configuration, that is, as long as no interaction carries information about it out of the system. In a previous work~\cite{P}, we showed that, within the indivisible stochastic interpretation, the relative entropy of coherence in the configuration basis~\cite{Baumgratz2014} can be interpreted as hidden configuration information, $L$: the part of the information about which configuration the system occupies that is neither visible in its configuration probabilities nor recorded outside it. We also showed that $L$ bounds indivisibility, and that registration lowers $L$, down to zero for complete registration.

The hidden information, $L$, is a property of the state at a given time: a potential, which the rest of the process may or may not use. To follow how much of it is used, we pair it with a second quantity. The manifested hidden information $M$ measures how much of what the system holds the outcome actually depends on, by comparing the outcome with that of the same process registered at that time. It never exceeds $L$, and unlike $L$ it can be obtained from configuration statistics alone. Between them, the two quantities describe a life cycle. Gates that mix the configurations of sites in a definite configuration create hidden information; gates that only permute configurations and multiply them by phases transform it; and only gates that mix the configurations of sites holding it make it count in the outcome.

In this picture, hidden information plays two distinct roles in a computation. First, it lets the outcome of a single run depend directly on relations among the values of a function. Deutsch's problem\footnote{Deutsch's problem is the one-bit case of the Deutsch--Jozsa problem~\cite{DeutschJozsa1992}.}~\cite{Deutsch1985,Cleve1998} shows this in its simplest form: with a single query, the parity \mbox{$f(0)\oplus f(1)$} of a function \mbox{$f:\{0,1\}\to\{0,1\}$} is found with certainty if the configuration is not registered at the query, but only with probability $1/2$ if it is. The gain is access to a relation among the values of $f$, not parallel evaluation of them: each run still yields a single sample. Second, hidden information lets reversible two-body gates compute non-affine functions, such as the AND computed by the Toffoli gate. Computations built only from affine functions over $\Ft$, the field of two elements, can be simulated classically~\cite{Gottesman1998,AaronsonGottesman2004}; irreversible gates can compute non-affine ones, but they register their inputs, and reversible two-body gates without hidden information compute only affine ones. The two roles are independent. Deutsch's problem uses only affine functions, and the Toffoli gate, acting on a configuration, is ordinary classical logic as a whole. A computational advantage needs both.

The conditions under which quantum dynamics resist efficient classical simulation are well established in complexity theory. We restate them as three requirements on hidden information, and derive bounds for each. It must be processed by non-affine operations: any construction of the Toffoli gate from two-body gates must hold, and manifest, a minimum amount of it, and for gates with more controls the number of steps holding it grows at least logarithmically. It must persist over many gates and be manifested across them: if it vanishes every few gates, or is held but hardly manifested from one such point to the next, the circuit can be simulated classically. And it must be protected from registration, which changes the outcome only to the extent that it removes hidden information that the outcome manifests.

These requirements can be sharpened. Many classically simulable circuits hold and manifest hidden information, but each known class of them corresponds to a specific restriction on it: no correlation between sites (product dynamics), support on an affine subspace with quadratic phases (Clifford circuits~\cite{Gottesman1998,AaronsonGottesman2004,DehaeneDeMoor2003}, also with few non-Clifford gates~\cite{BravyiGosset2016}), Gaussian structure (matchgate circuits~\cite{Valiant2002,TerhalDiVincenzo2002,Knill2001,JozsaMiyake2008}), bounded correlation across every cut (bounded entanglement~\cite{Vidal2003,JozsaLinden2003}), or erosion by registration faster than gates build it (noisy circuits~\cite{AharonovBenOr1996,Aharonov2023}). An advantage therefore requires unrestricted hidden information, free of all of these restrictions. Some of them recover the three requirements, and two add new conditions: the state must not be Gaussian, and it must be correlated across sites beyond bounded entanglement. One of these restrictions shows directly in configuration statistics: Clifford dynamics manifest hidden information only in whole bits, so a fractional amount witnesses non-Clifford dynamics. Even unrestricted hidden information is not sufficient, and neither the amount held nor the amount manifested measures how hard a circuit is. A deep circuit followed by its own inverse holds and manifests a great deal of hidden information, yet computes nothing. Difficulty belongs to the map that a circuit computes, not to the circuit, and we show how bounds of this kind can be stated.

None of this settles whether quantum computers are more powerful than classical ones (BPP versus BQP), but it serves our aim here: to give a physical picture of where that power comes from, and of what it takes to preserve it.

The rest of the paper is organized as follows. \Cref{sec:framework} sets out the picture: configurations, registration, hidden information held and manifested, and its life cycle. \Cref{sec:roles} presents the two roles of hidden information, with Deutsch's problem and the Toffoli gate as examples. \Cref{sec:registration} derives the three requirements, and \cref{sec:dictionary} discusses what they miss, including a dictionary between the known classically simulable classes and restrictions on hidden information. \Cref{sec:discussion} discusses a thermodynamic reading and open questions, and \cref{sec:conclusion} concludes. Results are stated in words in the main text; \cref{app:proofs} gives their formal statements and proofs, and \cref{app:related,app:numerics,app:dictionary} give the relation to other measures, numerical checks, and the tables of the dictionary.

% ===========================================================================
\section{Configurations, registration and hidden information}\label{sec:framework}

\subsection{Indivisible dynamics}

A system of $N$ qubits has configurations \mbox{$k=(k_1,\dots,k_N)\in\{0,1\}^N$}, and in the indivisible stochastic interpretation it occupies exactly one of them at every time. An interaction registers the configuration of a site when it carries information about that configuration out of the system, into a measuring device or into an environment that keeps a record. In the quantum description, the dynamics of the configurations is tracked by a density matrix, which we call the state. The state is not the configuration the system occupies: it is a tool for computing the probabilities of the configurations and of the transitions between them~\cite{Barandes2023,Barandes2023b}. In the configuration basis, its diagonal elements are the probabilities of the configurations, and its off-diagonal elements, the coherences, carry what the later dynamics needs beyond those probabilities. Registration of site $i$ acts on the state as dephasing in that site's configuration basis, $\Dc_i$, which removes the coherences between configurations that differ at site $i$; registration of every site acts as complete dephasing, $\Dc_S$, which removes all of them.

The dynamics of the system over an interval $[0,t']$ is a stochastic transition matrix $\Gamma(t',0)$, whose entry $\Gamma(t',0)_{lk}$ is the probability of ending in configuration $l$ when starting in $k$. The process is divisible at an intermediate time $t$ if
\begin{equation}\label{eq:divisible}
\Gamma(t',0) = \Gamma(t',t)\,\Gamma(t,0),
\end{equation}
where $\Gamma(t',t)_{lj}$ is the probability of the process to end at $t'$ in $l$ if it was given, for example by registration, that the configuration at time $t$ was $j$. Divisibility means that the configuration at $t$ screens off the past from the future: once the configuration at $t$ is known, how the system got there no longer matters. Classical Markovian dynamics are divisible at every time; quantum dynamics generally are not. A process registered at every step is divisible at every step, and so is an ordinary classical stochastic process. In this work we assume that the environment registers each site at a constant rate, and we count registration only at the boundaries between gates (\cref{app:proofs}).

Throughout this paper we read the failure of \cref{eq:divisible} as follows: \textbf{the system occupies a definite configuration throughout, but in the absence of registration the transition law need not factor through it.} This is more than not knowing which configuration the system occupies at $t$. Such lack of knowledge is already accounted for in \cref{eq:divisible}, whose matrix product averages over the intermediate configurations $j$ with their probabilities $\Gamma(t,0)_{jk}$, and it is this average that gives the wrong statistics. The cause lies in the process itself: as long as nothing outside the system holds a record of the configuration at $t$, the outcome probabilities are set by the last registered configuration, here the initial one, and by the dynamics over the whole interval since then.

\subsection{What the system holds}

Suppose the system starts in configuration $k$, and let $\sigma_k$ be its state at time $t$, from which the probabilities of the configurations at $t$, and of later transitions, are computed. Its hidden configuration information~\cite{P} is
\begin{equation}\label{eq:L}
L(\sigma_k) = S\big(\sigma_k \,\|\, \Dc_S[\sigma_k]\big),
\end{equation}
the relative entropy between the state and its complete dephasing, in bits. It is the part of the information about which configuration the system occupies that registration would remove: it is neither visible in the configuration probabilities at $t$ nor recorded anywhere outside the system. Mathematically, $L$ is the relative entropy of coherence in the configuration basis~\cite{Baumgratz2014}. When \mbox{$L=0$} the state is diagonal, and the process is divisible at $t$. The same definition with registration of a single site $i$, or of a set $A$ of sites, gives the local hidden information $L_i$ and $L_A$, the amounts that registering those sites alone would remove. For a pure state, $L_A$ is simply the Shannon entropy of the configuration of $A$.

The hidden information $L$ depends only on the state at $t$. It says how much configuration information is hidden then, not whether anything later depends on it. It is a \emph{potential}.

\subsection{What the outcome manifests}

Whether the potential is used depends on what follows. To see it, compare two runs of the same process from the same initial configuration: one left alone, and one in which all sites are registered at $t$. Let $q_k$ and $q_k^{\mathrm{div}}$ be the distributions of the final configuration in the two runs; the second is the divisible process of \cref{eq:divisible}. The \emph{manifested} hidden information is
\begin{equation}\label{eq:M}
M_k(t',t)=\Rel{q_k}{q_k^{\mathrm{div}}}.
\end{equation}
\Cref{eq:L,eq:M} are parallel: $L$ compares the state with its dephasing, and $M$ compares the outcomes to which these two states lead. Both outcomes are produced from them by the same later process, which cannot make two states more distinguishable than they were, so
\begin{equation}\label{eq:ML}
0\le M_k(t',t)\le L(\sigma_k).
\end{equation}
The outcome manifests at most what the system holds. Hidden information that it does not manifest is \emph{latent}. For the input $k$, the process is divisible at $t$ exactly when \mbox{$M_k=0$},\footnote{Divisibility here refers to the process's own transition matrix $\Gamma(t',t)$. A positive $M$ does not exclude that some other stochastic matrix composes with $\Gamma(t,0)$ to give $\Gamma(t',0)$; the Toffoli example of \cref{sec:quantum} excludes even that.} so \mbox{$L=0$} forces divisibility, but \mbox{$L>0$} does not exclude it. Registering a single site $i$, or a set $A$, at $t$ instead of all of them gives the local versions $M_i$ and $M_A$ in the same way, and $M_A$ never exceeds $L_A$.

The two outcomes can also be compared by their total-variation distance, $d(q_k,q_k^{\mathrm{div}})=\tfrac12\sum_l|q_k(l)-q_k^{\mathrm{div}}(l)|$, the largest difference between the probabilities they assign to any event. Error and failure probabilities are distances of this kind. Pinsker's inequality relates it to $M$, and with \cref{eq:ML} it gives
\begin{equation}\label{eq:thmP}
d(q_k,q_k^{\mathrm{div}})^2 \le \kappa\, M_k(t',t) \le \kappa\, L(\sigma_k),
\end{equation}
with \mbox{$\kappa=\ln2/2$}. The bound of this distance by $L$ is Theorem~1 of Ref.~\cite{P}, stated there for the indivisibility $\delta$;\footnote{The indivisibility of Ref.~\cite{P} is \mbox{$\delta=\frac{d_S}{d_S-1}\,d(q_k,q_k^{\mathrm{div}})$}, with \mbox{$d_S=2^N$} the number of configurations; the factor scales it to lie between $0$ and $1$.} $M$ is the step in between. For random circuits, this distance has been studied as an interference activity~\cite{KimHumbleKais2026}.

The two quantities are accessed differently. The held amount, $L$, is a property of the state, and obtaining it requires the coherences. The manifested amount, $M$, is a property of configuration statistics: it is obtained by comparing the outcomes of runs with and without registration at $t$. The registration need not be an actual measurement. A $Z$ gate on a qubit flips the sign of its coherences, so applying it in a random half of the runs removes them on average, exactly as registration does. The manifested amount can therefore be estimated on a device that reads out only configurations, by comparing the outcomes of runs with and without such random $Z$ gates at $t$.

\subsection{The life cycle of hidden information}

Gates can be sorted by what they do to configurations, and this sorting tells where hidden information is created, transformed and manifested (\cref{app:proofs}).

A gate that only permutes configurations and multiplies them by phases, which we call monomial, neither creates nor removes hidden information, and it manifests none. Classical reversible gates such as CNOT are monomial, and so are all diagonal gates, such as CZ or the $T$ gate. The former only rearrange hidden information among configurations; the latter act on it only through phases, which change what later gates will do with it.

A gate that mixes configurations, such as a Hadamard gate, creates hidden information when it acts on sites whose configuration is definite, and manifests none there.

The only gates that manifest hidden information are those that mix the configurations of sites that hold some. Such a gate manifests at most the hidden information local to the sites it acts on, and if it is close to a monomial gate, it changes the outcome only slightly.

A computation thus creates hidden information with mixing gates, transforms it with monomial gates, and makes it count only when mixing gates act on it again. IQP circuits~\cite{BremnerJozsaShepherd2011} show the three stages in their simplest form: Hadamard gates acting on a configuration, diagonal gates, and a final layer of Hadamard gates that manifests everything at once. The examples of \cref{sec:roles} follow the same pattern.

% ===========================================================================
\section{Two roles of hidden information}\label{sec:roles}

Hidden information plays two roles in a computation. It lets the outcome of a single run depend on relations among the values of a function (\cref{sec:buys}), and it lets reversible two-body gates compute non-affine functions (\cref{sec:toffoli}).

\subsection{Access to relations among the values of a function}\label{sec:buys}

Many computational problems ask not for a value of a function $f$ but for a relation among its values, such as a parity or a period. Suppose $f$ is evaluated once, on the configuration at time $t$. If that configuration is registered before the evaluation, each run probes $f$ at one configuration $j$, and by \cref{eq:divisible} the statistics are an average over $j$ of responses that each depend on $f$ only through the single value $f(j)$. A relation among the values must then be pieced together from many runs; for the period of a black-box function, their number can grow exponentially with the number of input bits (\cref{sec:notall}).

If instead the system holds hidden information when $f$ is evaluated, the statistics of a single run can depend on many values of $f$ jointly, to the extent that this hidden information is manifested. A run still yields only one sample, but that sample can carry information about the relation itself, which no single value $f(j)$ contains.

\subsubsection{The smallest example: Deutsch's problem}\label{sec:deutsch}

Take a function \mbox{$f:\{0,1\}\to\{0,1\}$} and ask whether it is constant or balanced, that is, for the parity \mbox{$f(0)\oplus f(1)$}. Two sites, a query $x$ and an ancilla $y$, start in configuration \mbox{$(x,y)=(0,1)$}. A Hadamard gate acts on each, the query gate maps $(x,y)$ to \mbox{$(x,y\oplus f(x))$}, and a final Hadamard gate acts on $x$. The final configuration of $x$ equals \mbox{$f(0)\oplus f(1)$} with certainty~\cite{Deutsch1985,Cleve1998}. The circuit follows the life cycle of \cref{sec:framework}: the Hadamard gates create two bits of hidden information, the query gate, a classical reversible gate, transforms it, and the final Hadamard gate manifests what the outcome needs.

Any process that is divisible just before the query does no better than chance. Its outcome is a mixture over the configuration $(x,y)$ at that time, and each term depends on $f$ only through $f(x)$. When $f$ is drawn uniformly from the four functions, the parity is independent of $f(x)$, so the average success is at most $1/2$.

Registering one or both sites just before the query shows what the outcome relies on (\cref{tab:deutsch}). Registering $x$ alone already brings success down to chance. Registering only $y$ leaves constant functions unaffected but makes balanced ones fail half the time: the parity reaches the outcome only while both configurations stay unregistered. The hidden information held just before the query is the same for every $f$, since $f$ has not yet acted, \mbox{$L_y=1$} bit; what $f$ determines is how much of it is manifested. For the site $y$,
\begin{equation}\label{eq:Mdeutsch}
M_y=f(0)\oplus f(1)\ \text{bits}:
\end{equation}
the relation sought is the manifested hidden information of $y$. The example shows the mechanism, not a large advantage: a classical computer needs only two queries. Exponential separations come from the same mechanism applied to structured functions of many bits.

\begin{table}[ht]
\centering\small
\caption{Deutsch's problem with registration just before the query: probability of the correct outcome, and hidden information of the registered sites, held ($L$) and manifested ($M$), in bits.}\label{tab:deutsch}
{\renewcommand{\arraystretch}{1.15}\begin{tabular}{lcccccc}
\hline
 & Held & \multicolumn{2}{c}{Constant $f$} & \multicolumn{2}{c}{Balanced $f$} & Average \\
\cline{3-6}
Registered & $L$ & Success & $M$ & Success & $M$ & success \\
\hline\hline
Nothing & -- & 1 & -- & 1 & -- & 1 \\
\hline
$y$ only & 1 & 1 & 0 & 0.5 & 1 & 0.75 \\
\hline
$x$ only & 1 & 0.5 & 1 & 0.5 & 1 & 0.5 \\
\hline
Both & 2 & 0.5 & 1 & 0.5 & 1 & 0.5 \\
\hline
\end{tabular}}
\end{table}

\subsubsection{The extent and limits of the gain}\label{sec:notall}

The values of $f$ are never available, only a sample from a law shaped by their relations. How much that helps depends on the relation sought. For unstructured search, each step shapes the law only weakly, and the gain is a square root, which is optimal~\cite{Grover1996,BBBV1997}. Other yes/no questions about $f$ allow a larger gain, but unless $f$ is promised to have some structure, the gain in the number of queries is at most a fourth power~\cite{AaronsonBKRT2021}, a limit recently reported to be nearly attained~\cite{OpenAI2026}. Period finding is the opposite case, in which $f$ is promised to be periodic: the period shapes the outcome law strongly enough to be read from a few samples. When $f$ is given as a black box, this yields a provably exponential advantage in the number of queries over any classical process (Simon's problem~\cite{Simon1997}); for factoring, where $f$ is known explicitly and the cost is computing time, the advantage over the best known classical algorithms is super-polynomial~\cite{Shor1994}, although a comparably fast classical algorithm has not been ruled out.

The configuration a run passes through is a hidden variable in the sense of Aaronson~\cite{Aaronson2002,Aaronson2005}: it has a definite value at all times and evolves by a stochastic rule. He showed that if the whole history of such a variable could be sampled, problems with no known efficient quantum algorithm, such as graph isomorphism, would become efficiently solvable. The indivisible picture shows why this power is not available. An indivisible process supplies transition probabilities from the times at which the configuration is registered, but in general no joint distribution over the configurations in between. Such a joint distribution can be restored if it is allowed to take negative or complex values, as in Kirkwood--Dirac descriptions of quantum processes~\cite{Onggadinata2026}; the negativity then takes the place of indivisibility. Sampling a history would require registering each intermediate configuration, and the history obtained is then that of a different, divisible process, from which the hidden information the computation uses has been removed. The history is definite, but it is hidden by the same condition that provides the advantage.

% ===========================================================================
\subsection{Non-affine functions from two-body gates}\label{sec:toffoli}

The function in Deutsch's problem has one input bit and is necessarily affine. For functions of many bits, the interesting cases are non-affine: the global structure of an affine $f$ can be found classically, by linear algebra. This is where the second role of hidden information comes in. Reversible classical two-body steps cannot evaluate a non-affine $f$ at all, and irreversible ones can only by registering their inputs, which would remove the joint dependence of \cref{sec:buys}. The Toffoli gate is the smallest case.

\begin{figure}[ht]
\centering
\includegraphics[width=\textwidth]{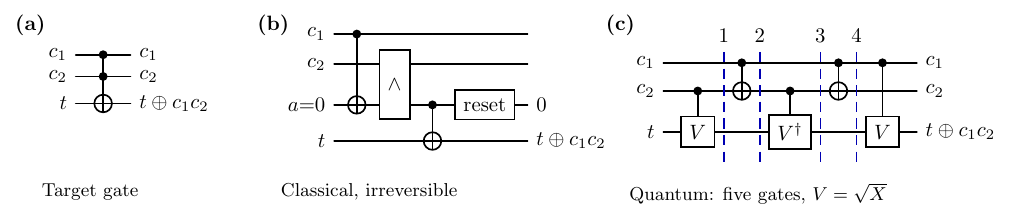}
\caption{Three ways to realize the Toffoli gate with two-body steps. (a)~The target gate. Reversible two-bit gates produce only affine maps and cannot realize it (\cref{sec:reversible}); a three-bit gate would be needed~\cite{Toffoli1980}. (b)~Classical, irreversible: copy $c_1$ onto an ancilla, replace it by \mbox{$a\wedge c_2$}, apply CNOT onto $t$, and reset the ancilla. The AND sits on the ancilla's configuration, and the irreversible steps cost Landauer heat, at least $k_BT\ln2$ per erased bit (\cref{sec:irreversible}). (c)~Quantum: five two-qubit gates with \mbox{$V=\sqrt{X}$}~\cite{Barenco1995}. No ancilla and no erasure are needed, but nothing may register the configuration at the four gate boundaries \mbox{$j=1,\dots,4$} (dashed lines), which carry hidden information for some inputs (\cref{fig:heatmap}a). Controlled-$V$ is not a Clifford gate (\cref{sec:quantum}).}\label{fig:circuits}
\end{figure}

The Toffoli gate maps $(c_1,c_2,t)$ to \mbox{$(c_1,c_2,t\oplus c_1c_2)$}. Its output depends on the AND of the two controls, a non-affine function over $\Ft$, the field of two elements, in which addition is XOR and multiplication is AND. The question is how dynamics made only of two-body steps can produce it. \Cref{fig:circuits} shows three settings.

\subsubsection{Classical reversible dynamics}\label{sec:reversible}

Every reversible two-bit gate is affine over $\Ft$: the 24 permutations of $\{0,1\}^2$ coincide with the 24 elements of the affine group $\mathrm{AGL}(2,2)$, which is why no two-bit reversible gate is computationally universal~\cite{AaronsonGrierSchaeffer2017}. Compositions of affine maps are affine, with or without ancillas returned to their initial values. The Toffoli gate is not affine, so reversible two-body classical dynamics cannot produce it.

\subsubsection{Classical irreversible dynamics}\label{sec:irreversible}

With an ancilla $a$ initialized to $0$, four steps acting on at most two bits suffice: copy $c_1$ onto $a$; replace $a$ by \mbox{$a\wedge c_2$}, which is irreversible; apply CNOT from $a$ to $t$; and reset $a$ to $0$, which erases it. The process is divisible at every step, and the AND sits on the ancilla's configuration between the second and the last step. The irreversible steps erase information, which costs heat by Landauer's principle. For uniformly random inputs, the second step lowers the entropy of the two bits it acts on by $0.5$~bit, and the reset lowers the entropy of the ancilla by \mbox{$h(1/4)\approx0.81$}~bit, where $h$ is the binary entropy. A device that acts only on those bits must therefore release at least about $1.3\,k_BT\ln2$ of heat per run. The cost does not come from the Toffoli gate itself, which is reversible, but from building it out of two-bit steps.

\subsubsection{Quantum dynamics}\label{sec:quantum}

With \mbox{$V=\sqrt{X}$}, five two-qubit gates implement the Toffoli gate exactly~\cite{Barenco1995}, the smallest number possible~\cite{YuDuanYing2013}. In order, they are controlled-$V$ (\mbox{$c_2\to t$}), CNOT (\mbox{$c_1\to c_2$}), controlled-$V^\dagger$ (\mbox{$c_2\to t$}), CNOT (\mbox{$c_1\to c_2$}) and controlled-$V$ (\mbox{$c_1\to t$}). The gate $V$ itself is a Clifford gate (\mbox{$V = HSH$}, with \mbox{$S=\mathrm{diag}(1,i)$}), but controlled-$V$ is not: up to Hadamard gates on the target it equals controlled-$S$. Since the Toffoli gate is not Clifford, some non-Clifford gate is unavoidable in any such construction. This is not the only five-gate construction; another, with less hidden information, is compared with it in \cref{sec:fivegate}. Unless stated otherwise, ``the five-gate Toffoli'' refers to the construction above, and we call the other the 1-bit construction.

Follow the input $(1,0,0)$. The first gate does nothing, since $c_2=0$, and the CNOT sets $c_2$ to $1$. The third gate then mixes the configurations of the target while it is definite, and so creates one bit of hidden information: the configuration after it is $(1,1,0)$ or $(1,1,1)$, each with probability $1/2$. The second CNOT, a monomial gate, carries this bit unchanged, and the last gate, which mixes the target's configurations again, manifests it, ending in $(1,0,0)$ with certainty.

The process is indivisible at the boundary after the third gate. From either configuration there, the last two gates lead to $(1,0,0)$ or $(1,0,1)$ with equal probability, so the divisible process of \cref{eq:divisible} would end in each half the time. The divisible process thus reaches the correct output with probability $1/2$, and \mbox{$M=\log_22=1$} bit: all the hidden information held is manifested. The same values are found at each of the four gate boundaries for the four inputs that carry hidden information there; for the other four inputs, \mbox{$L=M=0$}.

Replacing $\Gamma(t',t)$ by another stochastic matrix would not restore divisibility. The input $(1,0,1)$ leads to the same distribution after the third gate, yet it ends in $(1,0,1)$ with certainty, and no stochastic matrix can map one intermediate distribution to two different deterministic outcomes. The transition law from input to output does not factor through the configuration at that time.

Indivisibility itself does not require non-Clifford gates: two Hadamard gates in a row already make the process indivisible at the midpoint. What the non-Clifford gate adds is non-affine processing of hidden information (\cref{sec:affine}).

The classical construction stores the AND on a bit and pays for erasing it. The quantum construction never stores it on any bit and pays nothing in heat, but requires that nothing register the intermediate configuration. In this example, hidden information does the job that dissipation does classically.

% ===========================================================================
\section{What the advantage requires}\label{sec:registration}

\Cref{sec:roles} showed what hidden information does in a computation. This section asks what a computational advantage requires of it. There are three requirements, each necessary: hidden information must be processed by non-affine operations (\cref{sec:affine}), it must persist over many gates and be manifested across them (\cref{sec:persist}), and it must be protected from registration (\cref{sec:damage}). Even together, they are not sufficient (\cref{sec:dictionary}). The precise statements and their proofs are in \cref{app:proofs}, and numerical checks on explicit constructions are in \cref{app:numerics}.

We consider circuits of two-body unitary gates, each acting on at most two sites. Boundary $j$ lies between gates $j$ and \mbox{$j+1$}, and $\sigma_k^{(j)}$ is the state there for initial configuration $k$, with no registration. The quantities of \cref{sec:framework} are taken with $t$ at a boundary and $t'$ at the end of the circuit: $M^{(j)}$ is the hidden information held at boundary $j$ and manifested in the final outcome, and $L_i^{(j)}$ and $M_i^{(j)}$ are the local versions for site $i$. A bar denotes an average over initial configurations.

\subsection{Non-affine processing of hidden information}\label{sec:affine}

Reversible two-body dynamics without hidden information reach only affine maps (\cref{sec:reversible}), whereas a quantum circuit of two-body gates can realize the Toffoli gate (\cref{sec:quantum}). Hidden information makes the difference, and the way to see it is to remove it. Suppose every site is registered at every boundary. The effect of each gate then depends only on the configuration registered before it, and a two-body gate can do no more than move the configurations of two sites at random. This turns out to be the same as choosing at random among the reversible two-bit gates, all of which are affine. A quantum circuit registered at every boundary is therefore no more powerful than a random classical circuit of reversible two-bit gates, whatever its gates and however many it has (\cref{prop:affine}).

For a non-affine target this limits how often the circuit can succeed. Take $C^{N-1}X$, the NOT gate with \mbox{$N-1$} controls, and the 8 inputs in which $c_1$, $c_2$ and $t$ vary while the other controls equal $1$. With registration at every boundary, the success probability averaged over these inputs is at most $3/4$ (\cref{cor:threequarters}). A circuit that does nothing at all already reaches $3/4$, since the target should flip for only two of the eight inputs. Any two-body circuit that does better must hold hidden information at one or more of its boundaries, for at least one of these inputs; \cref{sec:damage} turns this into a lower bound on the amount.

For functions further from affine, one such boundary is not enough. The distance from affine is measured by the degree of a function as a polynomial over $\Ft$, the largest number of input bits multiplied together in any of its terms: $1$ for a non-constant affine function, $2$ for the target output of the Toffoli gate, and \mbox{$N-1$} for that of $C^{N-1}X$. Call a boundary \emph{hidden} if some configuration input leaves hidden information there. Between two boundaries that are not hidden, the input determines the configuration, so a single gate there is a reversible two-bit gate and cannot raise the degree. Raising it takes several gates in a row with hidden information held between them, and each hidden boundary can at most double the degree. A circuit that computes a function $f$ therefore has at least $\log_2\deg f$ hidden boundaries, rounded up, where $\deg f$ is the degree of $f$, and at least $\log_3\deg f$ hidden time steps if its gates act in parallel layers (\cref{prop:count}). For $C^{N-1}X$ the number grows at least logarithmically with $N$. The amount held at any one time need not grow: a ladder of Toffoli gates keeps it at 1 bit for every $N$ (\cref{app:numerics}). The argument adapts the standard degree argument for Boolean circuits, in which each layer of AND gates at most doubles the degree~\cite[Lemma~A.1]{HoyerSpalek2005} and a circuit with $k$ AND gates has degree at most \mbox{$k+1$}~\cite{BoyarPeraltaPochuev2000}; here hidden boundaries play the role of AND layers.

In circuits like these, which take each configuration to a single final configuration, held and manifested hidden information are closely tied. Both are entropies of the same distribution, that of the configuration of the registered sites at the boundary: $L$ is its Shannon entropy and $M$ its R\'enyi entropy of order~2, which is never larger and vanishes only when the Shannon entropy does (\cref{prop:renyi}). Hidden information held in such a circuit is thus never entirely latent, and how much of it is manifested no longer depends on the rest of the circuit. In the constructions of $C^{N-1}X$ of \cref{app:numerics}, the hidden information of a configuration input is carried by targets in equal superpositions, for which the two entropies coincide: all that is held is manifested.

Holding hidden information is not enough; it must also be processed non-affinely. Clifford circuits create hidden information, yet when they map configurations to configurations the map is affine, and they are efficiently simulable~\cite{Gottesman1998,AaronsonGottesman2004}. What they lack is non-affine action on the hidden information they hold, and this shows in the symmetry of the state. Clifford dynamics started from a configuration keep the state a stabilizer state, with the maximal group of $2^N$ Pauli symmetries (\cref{sec:dictionary}). A non-affine process does not by itself break this symmetry; non-affine operations acting on hidden information do. In the five-gate Toffoli, every state for a configuration input is a stabilizer state, with all 8 Pauli symmetries; the gate is non-affine only in how the hidden information depends on the input. With both controls prepared in $\ket{+}$, however, the output \mbox{$(\ket{000}+\ket{010}+\ket{100}+\ket{111})/2$} has only the trivial Pauli symmetry: its support is not an affine subspace, since \mbox{$010\oplus100\oplus111=001$} is not in it.

\subsection{Persistence}\label{sec:persist}

\Cref{sec:affine} asked what reversible two-body gates can compute, and found that they need hidden information to go beyond affine functions. Going beyond affine functions does not make a circuit hard to simulate, however. The Toffoli gate shows why: building it from two-body gates requires hidden information, but when it acts on a configuration, the input determines the output configuration and no hidden information is left, so the gate as a whole is ordinary classical logic. The same holds for a circuit made of many such stretches, however many $N$-body dependencies it composes.

A computational advantage therefore requires hidden information to persist. At a boundary where it vanishes, the state is a configuration, and a classical simulator can pick up from there. If this happens at least once every $b$ gates, the simulator only ever follows short stretches of the circuit, and the whole computation can be simulated classically at a cost that grows exponentially in $b$ but only linearly in the number of gates (\cref{prop:persist}). This is a variant of the simulation of circuits whose state remains a product of bounded blocks~\cite{JozsaLinden2003}. Any super-polynomial advantage therefore requires hidden information that, for some inputs, persists across a super-logarithmic number of gates. Complete registration at a boundary removes all hidden information there, so protection from registration is a precondition for persistence, not only for accuracy.

The requirement can be sharpened with $M$: hidden information that is held but hardly manifested does not help either. Choose checkpoints along the circuit, at most $b$ gates apart, and let a classical simulator follow each stretch exactly but, at each checkpoint, sample a configuration and continue from it, as if every site were registered there. The error this makes at a checkpoint is the hidden information held there and manifested by the next one, \mbox{$M_{r\to r+1}$}, and the total error is at most \mbox{$\sum_r\sqrt{\kappa M_{r\to r+1}}$} in total variation (\cref{prop:robust}). A super-polynomial advantage in sampling, up to a fixed error, thus requires hidden information that is not only held but also manifested across every such division of the circuit, for every choice of checkpoints with $b$ of order $\log G$. With a checkpoint at every boundary, the simulated circuit is the random affine circuit of \cref{sec:affine}.

The life cycle of \cref{sec:framework} tells where the error comes from. With a checkpoint at every boundary, each term is the hidden information that a single gate manifests. Monomial gates and gates acting on sites in a definite configuration manifest none, and a gate manifests at most the hidden information of the sites it acts on (\cref{eq:stepbound}). Only gates that mix the configurations of sites holding hidden information contribute.

This condition does not give a practical test of simulability, because the manifested amounts are known only from the quantum dynamics. Without them, only worst-case properties of the gates can be used, and these lead back to an existing simulation method of Ref.~\cite{Stahlke2014}, which gives a stronger guarantee for the same circuits (\cref{app:related}). What $M$ adds is input-specific: a gate that mixes the configurations of sites holding hidden information may still manifest little of it. The condition is therefore a necessary one, like the others in this section, not a method of simulation.

\subsection{Protection from registration}\label{sec:damage}

\Cref{sec:affine,sec:persist} showed that a computational advantage requires hidden information that is processed by non-affine operations and persists over many gates. Registration by the environment removes hidden information, usually not all at once but site by site, each with some probability. How much can it change the outcome?

Registering site $i$ at a boundary with probability $p$ changes the final configuration distribution by at most \mbox{$p\sqrt{\kappa M_i}$} in total variation, and therefore by at most \mbox{$p\sqrt{\kappa L_i}$}, whatever happens after the boundary (\cref{prop:damage}). A site that holds no local hidden information can be registered without any effect on the outcome: registration matters only to the extent that it removes hidden information. The same is true of a site whose hidden information is latent. Registering it removes hidden information, but none that the outcome depends on. Deutsch's problem illustrates the bound (\cref{tab:deutsch}). Just before the query each site holds \mbox{$L_i=1$} bit, so registering either one can change the outcome probabilities by at most $0.589$, and registering both, with \mbox{$L=2$} bits, by at most $0.833$ (\cref{eq:thmP}); the largest change in the table is $0.5$. For constant $f$, \mbox{$M_y=0$} also explains why registering $y$ has no effect, which \mbox{$L_y=1$} does not.

The bound extends to several sites, registered with any probability, and to registration at every boundary (\cref{prop:general,cor:every}). When the environment registers each site at rate $\gamma_0$ and gates last $\tau_g$, the probability of registration per site and boundary is \mbox{$p\approx\gamma_0\tau_g$}, and for weak registration the damage is bounded by $p$ times the sum, over boundaries and sites, of \mbox{$\sqrt{\kappa\bar L_i^{(j)}}$}, or of \mbox{$\sqrt{\kappa\bar M_i^{(j)}}$}.

When all sites are registered completely, the bound combines with the $3/4$ limit of \cref{sec:affine} to set a minimum on the hidden information needed to build $C^{N-1}X$, and the Toffoli gate in particular, from two-body gates. Averaged over the 8 inputs of that limit, any exact construction satisfies
\begin{equation}\label{eq:budget}
\sum_{j}\sqrt{\kappa\,\bar L^{(j)}} \;\ge\; \sum_{j}\sqrt{\kappa\,\bar M_{j\to j+1}} \;\ge\; \frac{1}{4},
\end{equation}
where $\bar M_{j\to j+1}$ is the hidden information held at boundary $j$ and manifested by the next gate (\cref{cor:toffoli}). Each term is a distance between distributions: it bounds how far registration at that boundary can move the outcome. The terms must add up to at least $1/4$, because the fully registered circuit, which is affine, fails on at least a quarter of the inputs. The AND that reversible classical dynamics would have to store on a configuration is carried, in the quantum circuit, by hidden information, and registering it completely makes the construction fail on at least a quarter of these inputs. The bound is loose: for the construction of Ref.~\cite{Barenco1995} the two sums are $1.67$ for the held and $0.71$ for the manifested hidden information, and for the 1-bit construction both are $0.83$ (\cref{app:numerics}).

Local hidden information also measures how sensitive a state is to registration. Ref.~\cite{P} defines the correlation number \mbox{$m_{\mathrm{eff}}=\sum_i\Lb_i/\Lb$}, the ratio of total local hidden information to hidden information. It ranges from $1$, when hidden information is carried site by site, to $N$ for a GHZ state, whose single bit of hidden information is lost by registering any one of its $N$ sites. It also sets a minimum rate at which registration removes hidden information, \mbox{$\gamma_0\sum_i\Lb_i=\gamma_0\,m_{\mathrm{eff}}\,\Lb$} \cite[Proposition~1]{P}: the larger $m_{\mathrm{eff}}$, the faster a given amount is lost. The correlation number measures registration sensitivity, not hardness. For a state with configuration distribution $\pi$ and single-site marginals $\pi_i$, \mbox{$L=H(\pi)$} and \mbox{$L_i=H(\pi_i)$}, so \mbox{$m_{\mathrm{eff}}=\sum_i H(\pi_i)/H(\pi)$}, a property of the configuration distribution alone. Deep random circuits, the standard hard case, give near-uniform distributions and \mbox{$m_{\mathrm{eff}}\to1$}, while the easy GHZ state has \mbox{$m_{\mathrm{eff}}=N$}.

A practical question follows: how large can a circuit be, without error correction, before registration spoils its outcome? A site can add to the damage at every boundary where it holds local hidden information, so what matters is the total exposure over the whole circuit, \mbox{$\sum_j\sum_i\Lb_i^{(j)}$}, rather than $m_{\mathrm{eff}}$, which describes one boundary at a time. Of this exposure, only the manifested part, \mbox{$\sum_j\sum_i\bar M_i^{(j)}$}, does damage. The constructions of $C^{N-1}X$ in \cref{app:numerics} show the difference. The correlation number $m_{\mathrm{eff}}$ stays between $1$ and about $1.5$ at every boundary, whereas the total exposure grows with $N$ and limits the size that can be reached (\cref{fig:exposure}). The limit depends on how the gates are built: for configuration inputs, a Toffoli that carries 1 bit instead of up to 4 raises it about fourfold. It also depends on what is done with the output. If later gates act on it, all the exposure counts; if it is read out directly, much of the hidden information is latent: for the ladder at \mbox{$N=10$} with superposed controls, $811$ bits of exposure are held, but only $19$ are manifested.

\Cref{tab:LM} summarizes how the held and the manifested hidden information compare.

\begin{table}[H]
\centering\small
\caption{Hidden information held at a boundary and its manifested part, for a set $A$ of sites.}\label{tab:LM}
{\renewcommand{\arraystretch}{1.15}\begin{tabularx}{\textwidth}{>{\raggedright\arraybackslash}p{3.4cm}>{\raggedright\arraybackslash}X>{\raggedright\arraybackslash}X}
\hline
 & Held, $L_A$ (potential) & Manifested, $M_A$ \\
\hline\hline
Compares & The state with its dephasing on $A$ & The outcomes these two states lead to \\
\hline
Depends on & The state at the boundary & The state and everything that follows, including the readout \\
\hline
Range & \mbox{$0\le L_A\le|A|$} bits & \mbox{$0\le M_A\le L_A$} \\
\hline
Vanishes when & Registering $A$ leaves the state unchanged & Registering $A$ leaves the outcome unchanged \\
\hline
Monomial gate & Leaves it unchanged & Manifests none \\
\hline
Gate on sites in a definite configuration & Can create some & Manifests none \\
\hline
Outcome a single configuration & Shannon entropy of the configuration of $A$ & R\'enyi-2 entropy of the same distribution \\
\hline
Clifford circuits from a configuration & Whole bits & Whole bits (\cref{sec:dictionary}) \\
\hline
Classical simulation & Exact, if none is held at regular checkpoints & Approximate, if little is manifested between checkpoints \\
\hline
Registering a site with probability $p$ changes the outcome by & At most $p\sqrt{\kappa L_i}$ & At most $p\sqrt{\kappa M_i}$ \\
\hline
Obtained from & The state & Configuration statistics with and without registration \\
\hline
\end{tabularx}}
\end{table}

% ===========================================================================
\section{What the requirements miss}\label{sec:dictionary}

A circuit can meet all three requirements of \cref{sec:registration} and still be easy to simulate classically. This section asks what such circuits have in common. The known classes of efficiently simulable dynamics turn out to be restrictions on hidden information, so an advantage requires hidden information free of all of them, which adds two further necessary conditions (\cref{sec:dict}). But neither the amount held nor the amount manifested measures how hard a circuit is (\cref{sec:notmeasure}), because difficulty belongs to the map that a circuit computes, not to the circuit itself (\cref{sec:map}).

\subsection{A dictionary of classical simulability}\label{sec:dict}

The known classes of efficiently simulable quantum dynamics that are defined by a structural criterion, such as a gate set, a noise model or an entanglement bound, each correspond to a restriction on hidden information. \Cref{tab:simulable} in \cref{app:dictionary} lists them: no hidden information left (registration after every gate), no correlation between sites (product dynamics), support on an affine subspace with quadratic phases (Clifford circuits, with $O(\log N)$ non-Clifford gates allowed at a cost exponential in their number), Gaussian structure (matchgate circuits with nearest-neighbor gates on a line), bounded correlation across every cut (bounded entanglement), and erosion by registration faster than gates build it (general circuits above a constant noise rate, and noisy random circuits).

Read in reverse, each class gives a necessary condition for an exponential advantage, backed by the theorem that makes the class simulable. Some of these conditions recover the requirements of \cref{sec:registration}: hidden information must be processed by non-affine operations, so that the state carrying it loses its stabilizer symmetry (non-Clifford), it must persist, and it must be protected from registration. Two conditions are new. First, the state must not be Gaussian (non-matchgate). This does not follow from the loss of stabilizer symmetry: matchgate dynamics can break that symmetry and still keep the state Gaussian. Second, the state must be correlated across sites beyond bounded entanglement, a property of the amplitudes and phases that $m_{\mathrm{eff}}$, which depends only on the configuration distribution, does not capture. This does not follow either: $\ket{T}^{\otimes N}$ lacks stabilizer symmetry but is a product state.

The loss of stabilizer symmetry has a direct meaning in configuration terms. A stabilizer state has amplitudes of equal magnitude on an affine subspace of $\{0,1\}^N$, with quadratic phase relations~\cite{DehaeneDeMoor2003}, and non-affine operations acting on hidden information can take the state out of this form. The restriction shows in what is manifested as well as in what is held: a Clifford circuit started from a configuration holds and manifests hidden information only in whole bits, for every set of sites, at every boundary, and whichever sites are read out (\cref{prop:clifford}). Since $M$ is obtained from configuration statistics alone (\cref{sec:framework}), this gives a test: a manifested amount that is not a whole number of bits shows that the process from the input to the readout is not a Clifford circuit. The converse does not hold. The five-gate Toffoli manifests whole bits for every configuration input, although it is not a Clifford gate. With both controls prepared in $\ket{+}$ and Hadamard gates acting on them before readout, however, it manifests $0.33$ bits in $c_1$ after the second gate, which no Clifford circuit can. Partial registration and other noise can also make $M$ fractional, so in an experiment the deviation from a whole number must exceed what noise alone would produce.

Clifford hidden information is efficiently simulable, but it is not ``classical logic'': for qubits the stabilizer subtheory is contextual and Bell-nonlocal, since the GHZ--Mermin argument and the Peres--Mermin square use only Clifford operations. Simulability and the existence of a local classical mechanism are different properties. For odd-dimensional qudits, stabilizer states have non-negative Wigner functions, and the two notions align more closely.

\Cref{app:dictionary} also lists the opposite side: classes of circuits for which hardness results are known, with the character of their hidden information (\cref{tab:hard}). These results are weaker than the simulability theorems. They hold either unconditionally but only against restricted classical models, as for constant-depth Clifford circuits, or conditionally on complexity conjectures, as for IQP circuits, boson sampling, random circuit sampling and universal quantum computation.

\subsection{Neither holding nor manifesting measures difficulty}\label{sec:notmeasure}

Even together, the conditions of this section and of \cref{sec:registration} are not sufficient. A generic deep circuit followed by its own inverse can meet them all in between, yet it is trivially simulable, since its output equals its input. What makes it easy is the relation between its two halves, not a restriction on the hidden information it holds, so the dictionary does not cover it.

The manifested amount does not resolve this, and in fact points the other way. At the midpoint, a deep random circuit followed by its inverse manifests almost all that it holds, since its outcome is a single configuration (\cref{sec:affine}). The same random circuit continued by further random gates holds as much, but manifests little at any single boundary: registering all sites there leaves a nearly uniform outcome, and the relative entropy to it of the exponentially distributed (Porter--Thomas) ideal probabilities is \mbox{$(1-\gamma_{\mathrm E})/\ln2\approx0.61$} bits for large $N$, with $\gamma_{\mathrm E}$ the Euler constant. Ref.~\cite{KimHumbleKais2026} reports the total-variation counterpart for random circuits on a line: the sum of the absolute differences between the two outcome distributions, twice the distance $d$ of \cref{eq:thmP}, averages $0.74$--$0.75$ for \mbox{$N=8$--$16$}, close to the Porter--Thomas value \mbox{$2/e\approx0.74$}. Simpler examples make the same point: Hadamard gates applied to $N$ sites and then undone hold $N$ bits and manifest all of them, although the circuit is trivial. A large manifested amount marks an outcome that is concentrated rather than spread, not a computation that is hard.

\subsection{Difficulty belongs to the map}\label{sec:map}

The circuit followed by its inverse shows what a sufficient condition, or any measure of difficulty, must refer to. Each half is a genuine computation; only their composition is trivial. The same holds for a circuit followed by the inverse of a different circuit that computes the same function. Recognizing such cases is hard in general: deciding whether a circuit acts almost as the identity on all configurations is QCMA-complete~\cite{WocjanJanzingBeth2003}, and on all states QMA-complete~\cite{JanzingWocjanBeth2003}. Held and manifested hidden information cannot recognize them either: when the outcome is a single configuration, both are fixed by the configuration distribution at each boundary, whatever the rest of the circuit does. Difficulty is a property of the map that a circuit computes, not of the particular circuit, so the natural objects are minima over all circuits that compute the same map. For the identity, the empty circuit holds no hidden information at all.

The bound of \cref{eq:budget} is already such a statement: it holds for every two-body circuit that implements $C^{N-1}X$, so it bounds the hidden information that any implementation of that map must manifest. The same argument gives a bound of this kind for any map. Measure how far a map is from the random affine maps of \cref{sec:affine}, by the smallest average distance between its outcomes and those of a random affine map on a given set of inputs. Every circuit of two-body gates that implements the map must then manifest, gate by gate, enough hidden information to cover this distance (\cref{eq:sieve}). The bound vanishes for the identity and for every affine map, and it is positive for every deterministic map that no affine map reproduces on the inputs considered; for $C^{N-1}X$ it gives back \cref{eq:budget}. Here the manifested amount is the right quantity, not the held one: a task whose outcome is spread, such as applying Hadamard gates to configurations and reading them out, requires any unitary circuit to hold hidden information, but none need be manifested.

The bound has three limits. It cannot grow with $N$, since a distance between distributions is at most $1$; a measure that grades difficulty would need a bound that grows, such as the one conjectured in \cref{sec:discussion}. It flags every map that is not affine, including classically easy ones such as the Toffoli gate, so it identifies maps that need hidden information, not maps that are hard. And it needs a family of inputs: an affine map can take a single input to any configuration, so for one input the distance is zero. Within these limits, it sets apart circuits such as a deep circuit followed by its inverse, whose map needs no hidden information at all.

% ===========================================================================
\section{Discussion and open questions}\label{sec:discussion}

The results of this paper do not depend on accepting that the configuration is definite: the bounds are statements about coherence and hold in any interpretation of quantum mechanics. What the indivisible stochastic formulation contributes is the question behind them, namely when the transition probabilities of a computation compose step by step, and what it takes for them not to.

The Toffoli comparison suggests a thermodynamic reading. Classically, non-affine logic from two-body steps is paid for by erasure, with heat exported to the environment. Quantum mechanically, it is paid for by the opposite: information must \emph{not} reach the environment. Error correction reconciles the two: it lets registration happen on syndromes while protecting the logical hidden information, at the extensive but small entropy-export cost estimated in Ref.~\cite{P}. The erasure-versus-registration trade-off is established here only for the Toffoli example, and whether it holds generally is open.

Several of our bounds are not tight. The bound of \cref{eq:budget} is far from tight for the constructions we checked. We count registration only at gate boundaries rather than treating it in continuous time. Partial registration (\mbox{$0<p<1$}) is bounded in \cref{app:damage}, but an interpolation between it and the affine-mixture result of \cref{sec:affine} (\mbox{$p=1$}) is not discussed in this work.

The scaling with $N$ raises a sharper question. For gates applied one at a time, the lower bound of \cref{sec:affine} on the number of hidden boundaries grows only logarithmically with $N$, while the constructions we know need a number that grows linearly; which of the two is the true scaling is open (\cref{app:numerics}). The bound also does not weigh how much hidden information each boundary carries. In every construction we checked, the hidden information summed over boundaries grows linearly with $N$, although the number of hidden boundaries and the peak amount scale very differently (\cref{fig:scaling}c). We conjecture that this holds for every two-body circuit that implements $C^{N-1}X$ exactly: for some configuration input $k$, \mbox{$\sum_jL(\sigma_k^{(j)})\ge cN$} with a constant \mbox{$c>0$}. Since \mbox{$M^{(j)}\le L$}, it would be enough to prove this for the manifested sum, $\sum_jM^{(j)}(k)$, which is fixed by how often complete registration at each boundary makes the circuit fail (\cref{sec:affine}). The two sums coincide for the ladder and the tree of \cref{app:numerics}, with either Toffoli.

Two known results support the conjecture. Classically, the AND of \mbox{$N-1$} bits needs at least \mbox{$N-2$} AND gates~\cite{BoyarPeraltaPochuev2000}. Quantum mechanically, implementing $C^{N-1}Z$ (which equals $C^{N-1}X$ up to Hadamard gates) exactly with Clifford gates and measurements consumes at least $N$ $\ket{T}$ states or $N/3$ $\ket{CCZ}$ states~\cite[Prop.~4.1]{Beverland2020}. A proof would need a lower bound on the hidden information that each non-Clifford resource must carry. Existing lower bounds from coherence~\cite{Bu2024} do not provide one: they bound the cohering power of the target unitary, the largest hidden information it can create from a single configuration, which is zero for any permutation of configurations. A numerical search found no counterexample for \mbox{$N\le5$}: the smallest worst-input total it found is \mbox{$2N-5$} bits (\cref{app:numerics}). The conjecture concerns exact constructions: the AND of any number of bits has probabilistic $\Ft$-polynomials of degree $O(\log(1/\epsilon))$ for error $\epsilon$~\cite{Razborov1987,Smolensky1987}, so an approximate version may scale quite differently with $N$.

While sufficient conditions remain open, the necessary ones may already be useful in the laboratory. A device whose dynamics fail any of them cannot offer an exponential advantage, so testing them would show whether there is room for one. Some of the quantities involved might be accessible in experiments: the total local hidden information, for example, sets a minimum rate at which registration removes hidden information (\cref{sec:damage}), so measuring that rate would bound it from above. The manifested part is accessible more directly, from configuration statistics alone (\cref{sec:framework}); with many sites, coarse-grained outcomes still give lower bounds on $M_i$. The result is a map of where and when a circuit needs protection. The same measurements test for non-Clifford dynamics (\cref{sec:dict}), provided noise is weak enough not to mask them. One possible application of our restatement is thus an experimental diagnostic of where a device's computational power can come from. Another is in circuit design: among constructions of the same gate, one can look for those that carry the least hidden information and are therefore least exposed to registration. For example, a Toffoli construction that carries 1 bit of hidden information instead of up to 4 lets an unprotected circuit be about four times larger, at least for configuration inputs (\cref{app:numerics}).

% ===========================================================================
\section{Conclusion}\label{sec:conclusion}

In the indivisible stochastic picture, a quantum computation is a single process whose configuration is definite at every time but leaves no record in between. What the system holds without a record is hidden configuration information, a potential; what the outcome draws from it is the manifested part. Gates that mix configurations create hidden information, gates that permute configurations and add phases transform it, and only gates that mix the configurations of sites holding it make it count. This information plays two roles: it lets the outcome of a single run depend on relations among the values of a function, and it lets reversible two-body gates compute non-affine functions. To provide an advantage, it must be processed by non-affine operations, persist and be manifested over many gates, and be protected from registration, and only the part that is manifested contributes to an advantage or needs protection. The known classes of efficiently simulable dynamics are restrictions on hidden information, so an advantage requires it unrestricted, which adds non-Gaussianity and correlation beyond bounded entanglement to the three requirements. Even unrestricted hidden information is not sufficient: neither the amount held nor the amount manifested measures difficulty, which belongs to the map that a circuit computes, and the conditions do not decide BPP versus BQP.

Stating the conditions in physical terms may be useful in several ways. Manifested hidden information can be obtained from configuration statistics alone, so it can show where and when a device most needs protection, and whether its dynamics go beyond Clifford ones. Hidden information also suggests a resource to be counted alongside gates and depth, both in its total over a computation and in how it is spread over time. Finally, the picture offers a physical account of quantum computation: a single process whose intermediate configurations leave no record, and whose outcome can therefore depend directly on relations among the values of a function, which no single value contains.

\section*{Acknowledgments}
The author would like to thank Scott Aaronson for a helpful discussion and correspondence.

\section*{AI usage statement}
In the initial stages of this work, its central question was explored in a discussion with the AI model Gemini~4 Hydrogen (Google). The work was then carried out with substantial assistance from the AI models Claude Opus~5.5 and Claude Opus~5.6 (Anthropic), which were used to develop and check arguments and proofs, to write and run the numerical calculations, to prepare the figures, to search the literature, and to draft and edit the text. The author directed the work, reviewed its results, and takes full responsibility for the content of this paper.

% ===========================================================================
\section*{Appendices}
\addcontentsline{toc}{section}{Appendices}
\begin{appendices}
\crefalias{section}{appendix}\crefalias{subsection}{appendix}
\renewcommand{\theproposition}{A.\arabic{proposition}}
\renewcommand{\thelemma}{A.\arabic{lemma}}
\renewcommand{\thecorollary}{A.\arabic{corollary}}

% ===========================================================================
\section{Formal statements and proofs}\label{app:proofs}

This appendix states precisely the results described in \cref{sec:framework,sec:registration,sec:dictionary}, and proves them. It follows the order of the main text.

\subsection{Setup}\label{app:setup}

We use the notation of Ref.~\cite{P}; its equation, lemma and theorem numbers are cited with it. The system consists of $N$ sites (here qubits). Single-site dephasing is \mbox{$\Dc_i[\rho]=\sum_a P_a^{(i)}\rho P_a^{(i)}$}, with $P_a^{(i)}$ the projector onto value $a$ of site $i$ \cite[Eq.~(37)]{P}; for a set $A$ of sites, \mbox{$\Dc_A=\bigcirc_{i\in A}\Dc_i$}, and complete dephasing is \mbox{$\Dc_S=\Dc_1\circ\dots\circ\Dc_N$}. Hidden information, its local version and its version for a set of sites are
\begin{equation}\label{eq:Ldefs}
L(\rho)=\Rel{\rho}{\Dc_S[\rho]},\qquad L_i(\rho)=\Rel{\rho}{\Dc_i[\rho]},\qquad L_A(\rho)=\Rel{\rho}{\Dc_A[\rho]},
\end{equation}
and each equals the increase of von Neumann entropy under the corresponding dephasing, e.g.\ \mbox{$L(\rho)=S(\Dc_S[\rho])-S(\rho)$} \cite[Eqs.~(7), (44) and Lemma~1]{P}. Entropies are in bits and \mbox{$\kappa=\ln2/2$}, so Pinsker's inequality reads \mbox{$\tfrac12\|\rho-\tau\|_1\le\sqrt{\kappa\,\Rel{\rho}{\tau}}$}~\cite{HiaiOhyaTsukada1981}, \cite[Eq.~(28)]{P}.

In \cref{eq:divisible}, \mbox{$\Gamma(t',t)_{lj}=\bra{l}\Ec_2(\proj{j})\ket{l}$}, where $\Ec_2$ is the channel from $t$ to $t'$; for an open system this assumes no system--environment correlations at $t$. The state at $t$ for initial configuration $k$ is \mbox{$\sigma_k=\Ec_1(\proj{k})$}, with $\Ec_1$ the channel from $0$ to $t$.

Each site has an independent environment that registers its configuration at rate $\gamma_0$ \cite[Eq.~(38)]{P}:
\begin{equation}\label{eq:master}
\dot\sigma_k = -\tfrac{i}{\hbar}[H,\sigma_k] + \gamma_0\sum_{i}\big(\Dc_i[\sigma_k]-\sigma_k\big).
\end{equation}
Over a time $\Delta t$ with $H$ switched off, site $i$ is registered with probability \mbox{$p=1-e^{-\gamma_0\Delta t}$}, through the channel \mbox{$\Rc_i^p=(1-p)\,\id+p\,\Dc_i$}. A two-body circuit is a sequence of unitary gates $U_1,\dots,U_G$, each acting on at most two sites. Registration acting during a gate is lumped at its end. This is exact for the sites the gate does not touch, since $\Dc_i$ then commutes with the gate, and an approximation for the sites it acts on. For a circuit meant to map each configuration $k$ to a single final configuration, the failure probability $\varepsilon_k$ is the probability of any other outcome, which equals the total-variation distance between the ideal and the actual output.

Let $q_k$ be the final configuration distribution for input $k$, and $q_k^{(j,A)}$ the one obtained when the sites in $A$ are completely registered at boundary $j$ and nothing else is changed. The manifested hidden information is
\begin{equation}\label{eq:Mdefs}
M_A^{(j)}(k)=\Rel{q_k}{q_k^{(j,A)}},
\end{equation}
written $M_i^{(j)}$ for a single site and $M^{(j)}$ for all sites; $M^{(j)}$ is \cref{eq:M} with $t$ at boundary $j$ and $t'$ at the end of the circuit.

\subsection{Held and manifested hidden information}\label{app:held}

\begin{proposition}\label{prop:manifested}
For any dynamics after boundary $j$, including further registration, \mbox{$0\le M_A^{(j)}(k)\le L_A(\sigma_k^{(j)})$}. With Pinsker's inequality, this gives \cref{eq:thmP}.
\end{proposition}

\begin{proof}
The distributions $q_k$ and $q_k^{(j,A)}$ are obtained from $\sigma_k^{(j)}$ and $\Dc_A[\sigma_k^{(j)}]$ by the same channel, the rest of the circuit followed by readout, and relative entropy cannot increase under a channel.
\end{proof}

For a pure state \mbox{$\proj{\psi}$} and any set $A$, the vectors $P_a\ket{\psi}$, with $P_a$ the projectors onto the configurations $a$ of $A$, are orthogonal with squared norms $\pi_A(a)$, the probabilities of those configurations. Hence
\begin{equation}\label{eq:Lpure}
L_A(\proj{\psi})=S\big(\Dc_A[\proj{\psi}]\big)=H(\pi_A).
\end{equation}

Complete registration of $A$ removes exactly $L_A$: since $\Dc_S\circ\Dc_A=\Dc_S$, $L(\Dc_A[\rho])=L(\rho)-L_A(\rho)$.

\begin{lemma}\label{lem:subadd}
For every set $A$ of sites and every $\rho$, \mbox{$L_A(\rho)\le\sum_{i\in A}L_i(\rho)$}. Moreover, \mbox{$L_i(\Dc_B[\rho])\le L_i(\rho)$} for every set $B$.
\end{lemma}

\begin{proof}
Since $\Dc_i$ and $\Dc_B$ commute, \mbox{$L_i(\Dc_B[\rho])=\Rel{\Dc_B[\rho]}{\Dc_B[\Dc_i[\rho]]}\le\Rel{\rho}{\Dc_i[\rho]}=L_i(\rho)$}, by monotonicity of relative entropy under $\Dc_B$. For the first claim, order $A$ as $i_1,\dots,i_m$ and telescope: \mbox{$L_A(\rho)=\sum_r L_{i_r}\big(\Dc_{\{i_1,\dots,i_{r-1}\}}[\rho]\big)\le\sum_r L_{i_r}(\rho)$}. For $A$ the set of all sites this is \cite[Lemma~5]{P}, the statement \mbox{$m_{\mathrm{eff}}\ge1$}.
\end{proof}

For the manifested quantities we have a counterpart only in a special case: when the outcome is a single configuration, \mbox{$M_i\le M$}, since by \cref{prop:renyi} both are R\'enyi-2 entropies, which cannot increase when a distribution is reduced to a marginal.

\subsection{The life cycle of hidden information}\label{app:lifecycle}

Let gate \mbox{$j+1$} act on the set $S$ of sites, with transition matrix \mbox{$(\Gamma_{j+1})_{lm}=|\bra{l}U_{j+1}\ket{m}|^2$}, and let $\pi^{(j)}$ be the configuration distribution of $\sigma_k^{(j)}$. The hidden information held at boundary $j$ and manifested by the next gate is
\begin{equation}\label{eq:onestep}
M_{j\to j+1}(k)=\Rel{\pi^{(j+1)}}{\Gamma_{j+1}\pi^{(j)}}.
\end{equation}

\begin{proposition}\label{prop:lifecycle}
\begin{enumerate}[label=(\alph*),leftmargin=2em]
\item If $U_{j+1}$ is monomial, that is, a permutation of configurations followed by phases, then \mbox{$M_{j\to j+1}(k)=0$} and \mbox{$L(\sigma_k^{(j+1)})=L(\sigma_k^{(j)})$}.
\item In general,
\begin{equation}\label{eq:stepbound}
M_{j\to j+1}(k)\le L_S\big(\sigma_k^{(j)}\big)\le H\big(\pi_S^{(j)}\big),
\end{equation}
where $\pi_S^{(j)}$ is the distribution of the configuration of $S$ at boundary $j$, with equality in the second inequality when $\sigma_k^{(j)}$ is pure, as in a unitary circuit. In particular, a gate acting on sites in a definite configuration manifests nothing.
\end{enumerate}
\end{proposition}

\begin{proof}
(a)~A monomial unitary maps each configuration to a single configuration, so \mbox{$\pi^{(j+1)}=\Gamma_{j+1}\pi^{(j)}$} exactly, whatever the state. It also maps each projector \mbox{$\proj{x}$} to a projector \mbox{$\proj{\varphi(x)}$}, so it commutes with $\Dc_S$ up to the permutation $\varphi$, \mbox{$\Dc_S[U\rho U^\dagger]=U\Dc_S[\rho]U^\dagger$}, and relative entropy is invariant under unitaries. (b)~Registering only the sites in $S$ before the gate gives the same configuration distribution after it as registering all sites, since registering the others commutes with the gate and with readout. The distribution $\Gamma_{j+1}\pi^{(j)}$ is therefore the outcome of the one-gate circuit with $S$ registered, and the first inequality is \cref{prop:manifested} for that circuit. For the second, write \mbox{$\rho=\sum_m\lambda_m\proj{\psi_m}$}. Joint convexity of relative entropy and \cref{eq:Lpure} give \mbox{$L_S(\rho)\le\sum_m\lambda_m H(\pi_S^{\psi_m})$}, and concavity of the Shannon entropy bounds this by $H(\pi_S)$. For a pure state, \cref{eq:Lpure} gives equality.
\end{proof}

For a gate close to a monomial one, \mbox{$U_{j+1}=WV$} with $W$ monomial and \mbox{$V=e^{-i\theta H}$}, \mbox{$\|H\|\le1$}, the two distributions in \cref{eq:onestep} differ only at first order in $\theta$:
\begin{equation}\label{eq:nearmono}
d\big(\pi^{(j+1)},\Gamma_{j+1}\pi^{(j)}\big)\le2\theta+\theta^2.
\end{equation}
Indeed, both are diagonals of states conjugated by $W$, which only permutes diagonals, so their difference is a permutation of the diagonal of $V\Delta V^\dagger$, with \mbox{$\Delta=\sigma_k^{(j)}-\Dc_S[\sigma_k^{(j)}]$}. Since $\Delta$ has zero diagonal, this is the diagonal of \mbox{$(V-\id)\Delta+\Delta(V^\dagger-\id)+(V-\id)\Delta(V^\dagger-\id)$}, and dephasing does not increase the trace norm, \mbox{$\|V-\id\|\le\theta$} and \mbox{$\|\Delta\|_1\le2$}.

\subsection{Non-affine processing}\label{app:affine}

\begin{proposition}\label{prop:affine}
If every boundary is completely registered, the transition matrix of a two-body circuit is a convex combination of permutation matrices of affine bijections of $\{0,1\}^N$ over $\Ft$. This holds with ancillas.
\end{proposition}

\begin{proof}
With complete registration, the state is diagonal at every boundary, so the process is divisible there: \mbox{$\Gamma=\Gamma_G\cdots\Gamma_1$}. Each $\Gamma_j$ acts nontrivially on at most two sites and is doubly stochastic, because $U_j$ is unitary. By Birkhoff's theorem~\cite{Birkhoff1946}, a doubly stochastic \mbox{$4\times4$} matrix is a convex combination of permutations of $\{0,1\}^2$. All 24 such permutations are affine (\cref{sec:reversible}), and so is each as a map of $\{0,1\}^N$. Expanding the product gives a convex combination of products of affine bijections, which are affine.
\end{proof}

\begin{corollary}\label{cor:threequarters}
Consider $C^{N-1}X$ with \mbox{$N\ge3$}, and the 8 inputs in which $c_1$, $c_2$ and $t$ vary, the remaining controls equal $1$ and any ancillas start in $0$. If every boundary is completely registered, the success probability averaged over these inputs is at most $3/4$.
\end{corollary}

\begin{proof}
On these inputs, each affine map's target output has the form \mbox{$a\oplus\alpha c_1\oplus\beta c_2\oplus\gamma t$}. If \mbox{$\gamma=0$}, it agrees with \mbox{$t\oplus c_1c_2$} on exactly half of the inputs. If \mbox{$\gamma=1$}, it agrees exactly when \mbox{$a\oplus\alpha c_1\oplus\beta c_2=c_1c_2$}, and $c_1c_2$ differs from every affine function of two bits on at least one of the four values of $(c_1,c_2)$. A convex combination cannot exceed its best term.
\end{proof}

A boundary $j$ is \emph{hidden} if \mbox{$L(\sigma_k^{(j)})>0$} for at least one configuration input $k$.

\begin{proposition}\label{prop:count}
Let a circuit of two-body unitary gates implement exactly, with ancillas starting and ending in $0$, a permutation of configurations one of whose output bits, $f$, has degree $\deg f$ as a polynomial over $\Ft$. Then the circuit has at least $\lceil\log_2\deg f\rceil$ hidden boundaries. For the target output of $C^{N-1}X$, \mbox{$\deg f=N-1$}.
\end{proposition}

\begin{proof}\leavevmode
\begin{enumerate}
\item Split the circuit at its non-hidden boundaries into segments. At each splitting boundary, and at the start and end, every state is pure with \mbox{$L=0$}, hence a configuration. Each segment therefore maps configurations injectively to configurations.
\item The gates of a segment divide the sites it touches into groups connected by those gates, and the segment acts on each group separately. It is known to map to configurations only the configurations it receives from the actual inputs, but on each group this map is injective and can be extended to a permutation of that group's configurations, which agrees with the circuit on every input. A group built by \mbox{$g'\le g$} of the segment's $g$ gates has at most \mbox{$g'+1$} sites. Each output bit of a permutation of $s$ bits is balanced, so its $\Ft$-degree is at most \mbox{$\max(1,s-1)\le g$}. A single gate (\mbox{$g=1$}) is therefore affine, as in \cref{sec:reversible}.
\item Substituting polynomials into polynomials at most multiplies degrees. The output degree is therefore at most \mbox{$\prod_r g_r\le\prod_r 2^{g_r-1}=2^h$}, where \mbox{$h=\sum_r(g_r-1)$} is the number of internal boundaries of the segments, i.e.\ the number of hidden boundaries.
\item Hence \mbox{$2^h\ge\deg f$}. The target output of $C^{N-1}X$ is \mbox{$t\oplus c_1\cdots c_{N-1}$}, of degree \mbox{$N-1$}. For \mbox{$\deg f=1$} the bound is zero, consistent with \cref{prop:affine}.\qedhere
\end{enumerate}
\end{proof}

\paragraph{Parallel gates.} If gates on disjoint sites act simultaneously in layers, hidden time boundaries are defined the same way. A segment of $D$ layers gives each output bit a light cone of at most $2^D$ sites, so its degree is at most \mbox{$2^D-1$} (or $1$ for \mbox{$D=1$}), with \mbox{$D-1$} internal hidden boundaries. Since \mbox{$2^{h+1}-1\le3^h$} for \mbox{$h\ge1$}, the same argument gives at least $\lceil\log_3\deg f\rceil$ hidden time boundaries.

\begin{proposition}\label{prop:renyi}
Let a circuit of unitary gates take input $k$ to a single final configuration, and let $\pi_A$ be the distribution of the configuration of $A$ in $\sigma_k^{(j)}$. Then
\begin{equation}\label{eq:renyi}
L_A(\sigma_k^{(j)})=H(\pi_A),\qquad M_A^{(j)}(k)=H_2(\pi_A)=-\log_2\sum_a\pi_A(a)^2,
\end{equation}
the Shannon and the R\'enyi-2 entropy, and completely registering $A$ at boundary $j$ makes the circuit fail with probability \mbox{$1-\sum_a\pi_A(a)^2$}. Hence $M_A^{(j)}$ vanishes only if $L_A$ does, and the two are equal if and only if $\pi_A$ is uniform on its support.
\end{proposition}

\begin{proof}
The first equality is \cref{eq:Lpure}. Let \mbox{$\sigma_k^{(j)}=\proj{\psi}$}, let $U$ be the rest of the circuit and $y$ the final configuration, so that \mbox{$U^\dagger\ket{y}=\ket{\psi}$} up to a phase. After registration, $y$ has probability \mbox{$\sum_a|\bra{y}UP_a\ket{\psi}|^2=\sum_a|\bra{\psi}P_a\ket{\psi}|^2=\sum_a\pi_A(a)^2$}. Since $q_k$ is concentrated on $y$, $M_A^{(j)}$ is minus the logarithm of this probability.
\end{proof}

\subsection{Persistence}\label{app:persist}

\begin{proposition}\label{prop:persist}
Consider a circuit of $G$ two-body unitary gates, started from a configuration $k$. Suppose that between any two consecutive boundaries with \mbox{$L(\sigma_k^{(j)})=0$}, counting the start and the end of the circuit as such boundaries, there are at most $b$ gates. Then the final configuration distribution for input $k$ can be computed classically in time \mbox{$O(G\cdot2^b)$}.
\end{proposition}

\begin{proof}
At a boundary with \mbox{$L(\sigma_k^{(j)})=0$}, the state is pure and diagonal, hence a configuration. A classical simulator follows the circuit from that configuration, storing one state vector for each group of sites connected by the gates applied since then; a gate joining two groups merges their vectors. A group built by \mbox{$g'\le b$} gates has at most \mbox{$g'+1$} sites, so each gate costs $O(2^{b+1})$ operations. Whenever a group's state becomes a configuration, the simulator records it and releases the group.
\end{proof}

Choose checkpoints \mbox{$j_1<\dots<j_R$} among the boundaries, with at most $b$ gates between consecutive ones, counting the start and the end of the circuit. Let $\pi^{(r)}$ be the configuration distribution of $\sigma_k^{(j_r)}$, let \mbox{$\pi^{(R+1)}=q_k$}, and let $\Gamma_r$ be the transition matrix of the gates between checkpoints $r$ and \mbox{$r+1$}. The hidden information held at checkpoint $r$ and manifested by the next one is
\begin{equation}\label{eq:step}
M_{r\to r+1}(k)=\Rel{\pi^{(r+1)}}{\Gamma_r\pi^{(r)}}\le L\big(\sigma_k^{(j_r)}\big),
\end{equation}
by \cref{prop:manifested} applied to the part of the circuit that ends at checkpoint \mbox{$r+1$}. With a checkpoint at every boundary, this is \cref{eq:onestep}.

\begin{proposition}\label{prop:robust}
For any such choice of checkpoints, a classical algorithm can sample, in time \mbox{$O(G\cdot2^b)$} per sample, from a distribution within total-variation distance \mbox{$\sum_{r=1}^{R}\sqrt{\kappa\,M_{r\to r+1}(k)}$} of the final configuration distribution $q_k$.
\end{proposition}

\begin{proof}
The algorithm follows the circuit as in the proof of \cref{prop:persist}, but at each checkpoint it samples a configuration and continues from it, as if all sites were registered there. Its output distribution is \mbox{$\Gamma_R\cdots\Gamma_1\pi^{(1)}$}, since the first stretch is simulated exactly. Let \mbox{$g_r=\Gamma_R\cdots\Gamma_r\pi^{(r)}$} for \mbox{$r\le R$} and \mbox{$g_{R+1}=q_k$}. Then $g_{r+1}$ and $g_r$ result from applying the same stochastic matrices to $\pi^{(r+1)}$ and $\Gamma_r\pi^{(r)}$, so their distance is at most \mbox{$d(\pi^{(r+1)},\Gamma_r\pi^{(r)})$}, and by Pinsker's inequality at most \mbox{$\sqrt{\kappa\,M_{r\to r+1}(k)}$}. Summing over $r$ gives the claim.
\end{proof}

\subsection{Protection from registration}\label{app:damage}

\begin{proposition}\label{prop:damage}
Let the dynamics after boundary $j$ be any channel, including further registration. Registering site $i$ at boundary $j$ with probability $p$ changes the final configuration distribution for input $k$ by at most \mbox{$p\sqrt{\kappa\,M_i^{(j)}(k)}\le p\sqrt{\kappa\,L_i(\sigma_k^{(j)})}$} in total variation.
\end{proposition}

\begin{proof}
Since \mbox{$\sigma-\Rc_i^p[\sigma]=p\,(\sigma-\Dc_i[\sigma])$}, the final distribution changes by \mbox{$p\,(q_k-q_k^{(j,i)})$}. Pinsker's inequality with \mbox{$\Rel{q_k}{q_k^{(j,i)}}=M_i^{(j)}(k)$} gives the first bound, and \cref{prop:manifested} the second.
\end{proof}

Registering each site of a set $B$ with probability $p$ is the channel
\begin{equation}\label{eq:Rp}
\Rc_B^p=\bigcirc_{i\in B}\big[(1-p)\,\id+p\,\Dc_i\big]=\sum_{A\subseteq B}p^{|A|}(1-p)^{|B|-|A|}\,\Dc_A,
\end{equation}
where the second form uses that the $\Dc_i$ commute, and \mbox{$\Dc_\emptyset=\id$}.

\begin{proposition}\label{prop:general}
Let each site of a set $B$ be registered with probability $p$ at boundary $j$, and let the dynamics after $j$ be any channel. Then the final configuration distribution for input $k$ changes in total variation by at most
\begin{equation}\label{eq:damage}
\sum_{\emptyset\neq A\subseteq B}w_A\sqrt{\kappa\,M_A^{(j)}(k)}\;\le\;\sum_{\emptyset\neq A\subseteq B}w_A\sqrt{\kappa\,L_A\big(\sigma_k^{(j)}\big)}\;\le\;\sum_{\emptyset\neq A\subseteq B}w_A\sqrt{\kappa\sum_{i\in A}L_i\big(\sigma_k^{(j)}\big)},
\end{equation}
with \mbox{$w_A=p^{|A|}(1-p)^{|B|-|A|}$}. To first order in $p$ the first form is \mbox{$p\sum_{i\in B}\sqrt{\kappa\,M_i^{(j)}(k)}+O(p^2)$} and the last \mbox{$p\sum_{i\in B}\sqrt{\kappa\,L_i(\sigma_k^{(j)})}+O(p^2)$}; the neglected terms grow with $|B|$, so these forms need \mbox{$|B|\,p\ll1$}.
\end{proposition}

\begin{proof}
Because the weights of $\Rc_B^p$ sum to one, \mbox{$\sigma-\Rc_B^p[\sigma]=\sum_{\emptyset\neq A\subseteq B}w_A\,(\sigma-\Dc_A[\sigma])$}. The rest follows as for \cref{prop:damage}, with the triangle inequality, Pinsker's inequality for $q_k$ and $q_k^{(j,A)}$, \cref{prop:manifested}, and \cref{lem:subadd}.
\end{proof}

\begin{corollary}\label{cor:every}
With every site registered with probability $p$ at every boundary, the failure probability averaged over initial configurations obeys
\begin{equation}\label{eq:every}
\bar\varepsilon \;\le\; \sum_{j=1}^{G-1}\sum_{A\neq\emptyset} p^{|A|}(1-p)^{N-|A|}\sqrt{\kappa\sum_{i\in A}\Lb_i^{(j)}} \;=\; p\sum_{j=1}^{G-1}\sum_{i=1}^{N}\sqrt{\kappa\,\Lb_i^{(j)}} \;+\; O(p^2).
\end{equation}
\end{corollary}

\begin{proof}
As in the proof of \cref{cor:toffoli}, compare the circuits registered at boundaries \mbox{$j,\dots,G-1$} only, now using \cref{prop:general} at each boundary, and average with the concavity of the square root \cite[Theorem~1(b)]{P}.
\end{proof}

When registration is weak (\mbox{$Np\ll1$}), the first-order term of \cref{eq:every} dominates. If each site is registered at rate $\gamma_0$ and gates last $\tau_g$, then \mbox{$p\approx\gamma_0\tau_g$} at each boundary, and the average failure is at most \mbox{$\gamma_0\tau_g\sum_j\sum_i\sqrt{\kappa\,\Lb_i^{(j)}}$}. The same local quantities set how fast hidden information is lost: by Proposition~1 of Ref.~\cite{P}, registration removes it at a rate of at least \mbox{$\gamma_0\sum_i\Lb_i=\gamma_0\,m_{\mathrm{eff}}\,\Lb$}. To first order in $p$, $\Lb_i^{(j)}$ in the damage bound can be replaced by its manifested part $\bar M_i^{(j)}$: $L_i$ governs how fast hidden information is lost, $M_i$ how much that loss matters.

\begin{corollary}\label{cor:toffoli}
Any circuit of two-body unitary gates that implements $C^{N-1}X$ exactly satisfies \cref{eq:budget}, with $\Lb^{(j)}$ and \mbox{$\bar M_{j\to j+1}$} of \cref{eq:onestep} averaged over the 8 inputs of \cref{cor:threequarters} and the sums running over \mbox{$j=1,\dots,G-1$}. If the circuit reaches only average success \mbox{$1-\varepsilon$} on those inputs, the right-hand side becomes \mbox{$1/4-\varepsilon$}.
\end{corollary}

\begin{proof}
Let $H_j$ be the circuit completely registered at boundaries \mbox{$j,\dots,G-1$} only, so that $H_G$ is the ideal circuit and $H_1$ the fully registered one. The circuits $H_j$ and $H_{j+1}$ differ only at boundary $j$, where both arrive in the unregistered state $\sigma_k^{(j)}$ and only $H_j$ registers it. After gate \mbox{$j+1$} their configuration distributions differ by at most $\sqrt{\kappa\,M_{j\to j+1}(k)}$ in total variation, and the registered steps that follow, the same in both, cannot increase the difference. Summing over $j$, averaging over the 8 inputs and using the concavity of the square root bounds the failure of $H_1$ by $\sum_j\sqrt{\kappa\,\bar M_{j\to j+1}}\le\sum_j\sqrt{\kappa\,\Lb^{(j)}}$, while \cref{cor:threequarters} bounds it from below by $1/4$. In the inexact case, the failure of $H_1$ is at most $\varepsilon$ plus its distance from the unregistered circuit.
\end{proof}

\subsection{Clifford circuits}\label{app:clifford}

\begin{proposition}\label{prop:clifford}
Let a circuit of Clifford gates start from a configuration $k$, and let its outcome be the configuration of a set $B$ of sites, so that $q_k$ and $q_k^{(j,A)}$ in \cref{eq:Mdefs} are distributions of that configuration. Then for every boundary $j$ and every set $A$ of sites, both $L_A(\sigma_k^{(j)})$ and $M_A^{(j)}(k)$ are whole numbers of bits.
\end{proposition}

\begin{proof}
The state $\ket{\psi}$ at boundary $j$ is a stabilizer state, so its configuration is uniformly distributed on an affine subspace of $\Ft^N$~\cite{DehaeneDeMoor2003}. So is the configuration of any set of sites, since a linear projection maps a uniform distribution on an affine subspace to a uniform one on its image. By \cref{eq:Lpure}, $L_A$ is the logarithm of the size of the support of $\pi_A$. For $M_A$, write registration as an average over Pauli operators, \mbox{$\Dc_A[\rho]=2^{-|A|}\sum_{z}Z^z\rho Z^z$}, with \mbox{$z\in\Ft^{A}$} and \mbox{$Z^z=\prod_{i\in A}Z_i^{z_i}$} \cite[Eq.~(77)]{P}. The rest of the circuit, $R$, maps each $Z^z$ to a Pauli operator, \mbox{$RZ^zR^\dagger\propto X^{a(z)}Z^{b(z)}$}, with $a$ linear in $z$. The factor $Z^{b(z)}$ leaves the configuration probabilities unchanged and $X^{a(z)}$ shifts them by $a(z)$. Let the unregistered outcome of all sites be uniform on \mbox{$x_0+V$}. Since $a(z)$ is uniformly distributed on the subspace \mbox{$W=a(\Ft^{A})$} when $z$ is, the registered outcome is uniform on \mbox{$x_0+V+W$}. With $\Pi_B$ the projection onto the sites in $B$, the two outcomes of $B$ are uniform on \mbox{$\Pi_B(x_0+V)\subseteq\Pi_B(x_0+V+W)$}, and the relative entropy of the first to the second is \mbox{$\dim\Pi_B(V+W)-\dim\Pi_B(V)$}.
\end{proof}

The $0.33$ bits quoted in \cref{sec:dict} for the five-gate Toffoli with superposed controls are computed exactly in \cref{sec:fivegate}.

\subsection{A bound for any map}\label{app:sieve}

Let $f$ take each configuration $k$ in a set $K$ to an outcome distribution $q_k$, and let
\begin{equation}\label{eq:daff}
d_{\mathrm{aff}}(f;K)=\min_\mu\frac{1}{|K|}\sum_{k\in K}d\Big(q_k,\sum_\phi\mu(\phi)\,e_{\phi(k)}\Big),
\end{equation}
minimized over probability distributions $\mu$ on the affine bijections $\phi$ of $\{0,1\}^N$, where $e_y$ is the distribution concentrated on the configuration $y$. It is the smallest average total-variation distance between the outcomes of $f$ and those of a random affine map.

\begin{proposition}\label{prop:sieve}
Every circuit of two-body unitary gates that implements $f$ satisfies
\begin{equation}\label{eq:sieve}
\sum_{j=1}^{G-1}\sqrt{\kappa\,\bar M_{j\to j+1}}\;\ge\;d_{\mathrm{aff}}(f;K),
\end{equation}
with \mbox{$\bar M_{j\to j+1}$} of \cref{eq:onestep} averaged over $K$.
\end{proposition}

\begin{proof}
With a checkpoint at every boundary, \cref{prop:robust} bounds the distance of $q_k$ from \mbox{$\Gamma_G\cdots\Gamma_1$} applied to $k$ by \mbox{$\sum_j\sqrt{\kappa M_{j\to j+1}(k)}$}. By \cref{prop:affine}, \mbox{$\Gamma_G\cdots\Gamma_1$} applied to $k$ is \mbox{$\sum_\phi\mu(\phi)\,e_{\phi(k)}$} for a $\mu$ that does not depend on $k$. Averaging over $K$ and using the concavity of the square root gives \cref{eq:sieve}.
\end{proof}

The bound vanishes for the identity and for every affine map, and it is positive for every deterministic map that no affine bijection reproduces on $K$. For $C^{N-1}X$ on the 8 inputs of \cref{cor:threequarters} it is at least $1/4$, which recovers \cref{cor:toffoli}.

% ===========================================================================
\section{Related measures}\label{app:related}

\Cref{prop:robust} differs from the simulation of Ref.~\cite{Stahlke2014}, which estimates the expectation value of a two-outcome measurement by sampling Feynman paths from a pair of Markov chains, at a cost that grows with the product, over all operations, of their interference-producing capacities. That capacity is a worst-case property of each operation, at least $1$ for a unitary and equal to $1$ only for permutations with phases, and it can be evaluated before simulating. The manifested amount $M_{r\to r+1}(k)$, by contrast, depends on the input and on what the rest of the circuit does with it, and it vanishes for every stretch whose outcome agrees with that of the divisible process. In exchange, \cref{prop:robust} gives no test that can be applied in advance, since the manifested amounts are known only from the quantum dynamics, and its error is fixed by the circuit rather than chosen.

Without the state, only \cref{prop:lifecycle} and the bound of \cref{eq:nearmono} for gates close to monomial ones can be used, and they lead back to Ref.~\cite{Stahlke2014}. Call a site definite if it has been acted on only by monomial gates whose other sites were also definite; its configuration is then known classically. These facts then give a condition that can be checked from the description of the circuit: a sampling error of order $\sum_j\theta_j$, summed over the gates that are not monomial and act on sites that are not definite. Ref.~\cite{Stahlke2014} covers the same circuits with a stronger guarantee. There, a gate acting on definite sites amounts to preparing a fresh state, part of a product initial state; a monomial gate has interference-producing capacity $1$; and the capacity of a gate close to a monomial one exceeds $1$ only by an amount of order $\theta$, so that the cost of the simulation grows only exponentially in $\sum_j\theta_j$, at any chosen accuracy.

Ref.~\cite{KimHumbleKais2026} studies random circuits with an interference activity defined by dephasing once at a cut, in the configuration basis, and comparing the outcome with that of the undisturbed circuit by their $L^1$ distance. This is twice the distance $d$ of \cref{eq:thmP}, with $t$ at the cut. It does not use relative entropy, bounds by coherence, or registration of individual sites.

% ===========================================================================
\section{Numerical checks}\label{app:numerics}

\subsection{Five-gate constructions of the Toffoli gate}\label{sec:fivegate}

\begin{figure}[ht]
\centering
\includegraphics[width=0.92\textwidth]{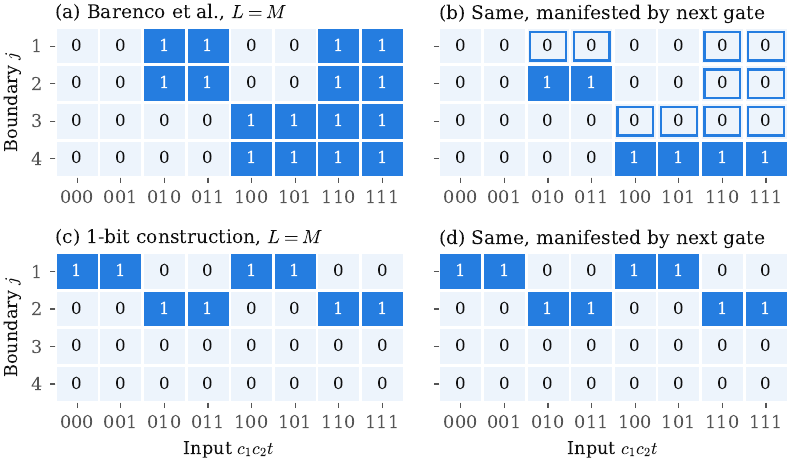}
\caption{Hidden information of the two five-gate constructions of the Toffoli gate for each configuration input \mbox{$k=c_1c_2t$} and boundary $j$, in bits. (a)~The construction of Ref.~\cite{Barenco1995} (\cref{sec:quantum}): hidden information held, $L(\sigma_k^{(j)})$, which equals the part manifested in the final outcome, $M^{(j)}(k)$ (\cref{prop:renyi}). (b)~The part of it manifested already by the next gate, $M_{j\to j+1}(k)$ of \cref{eq:step}; outlined cells hold 1 bit that the next gate does not manifest. (c,d)~The same for the 1-bit construction described below, where the next gate manifests all that is held. In both, every nonzero entry is local hidden information of the target alone (\mbox{$L=L_t$}), so \mbox{$m_{\mathrm{eff}}=1$} for configuration inputs. The average over inputs is \mbox{$\Lb^{(j)}=0.5$} bit at every boundary in (a), and at the first two boundaries only in (c).}\label{fig:heatmap}
\end{figure}

\begin{figure}[!t]
\centering
\includegraphics[width=\textwidth]{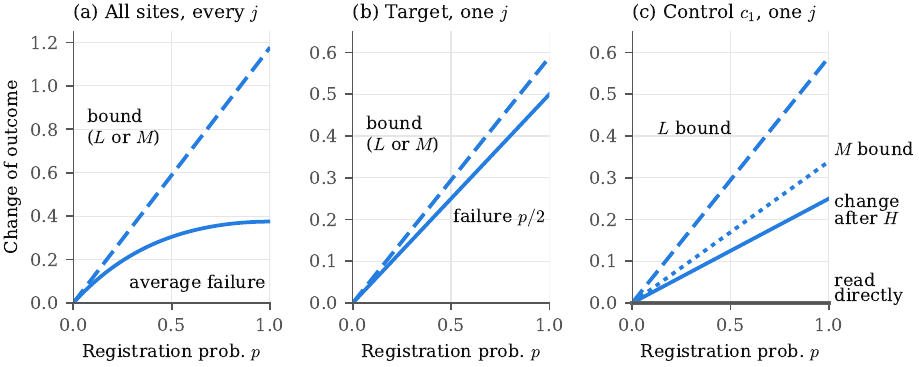}
\caption{Effect of registration on the five-gate Toffoli construction of Ref.~\cite{Barenco1995}, computed exactly. (a)~All three sites registered with probability $p$ at every boundary: average failure over the 8 inputs (solid) and the average of the per-input bounds of \cref{cor:every} (dashed). The bound is nearly tight for small $p$ and loose for large $p$; at \mbox{$p=1$} the failure is $0.375$. (b)~Only the target registered, with probability $p$, at one boundary: failure for the 4 inputs that carry hidden information there (solid, $p/2$) and the bound of \cref{prop:damage} (dashed, \mbox{$\sqrt{\kappa}\,p\approx0.589\,p$}). In (a) and (b) the bounds from $L$ and from $M$ coincide, since \mbox{$M_i=L_i$} for configuration inputs. (c)~A case where they differ: both controls prepared in $\ket{+}$ and $c_1$ registered after gate~2. With Hadamards on the controls before readout, the outcome changes by $0.25\,p$ in total variation (solid); the bound from \mbox{$M_{c_1}=0.33$} bits (dotted) is closer to it than that from \mbox{$L_{c_1}=1$} bit (dashed). If the output is read directly, \mbox{$M_{c_1}=0$} and the outcome does not change (gray).}\label{fig:failure}
\end{figure}

The construction of \cref{sec:quantum} (\mbox{$G=5$}, four boundaries) satisfies all of the bounds of \cref{sec:registration} and \cref{app:proofs}; the values in \cref{tab:fivegate} and \cref{fig:failure,fig:heatmap} were computed exactly. The table also lists the 1-bit construction described at the end of this subsection. \Cref{fig:heatmap}a shows which inputs lead to hidden information, and when. At each boundary, four of the eight configuration inputs give 1~bit of hidden information and the other four give none: the four are those with \mbox{$c_2=1$} at the first two boundaries, and those with \mbox{$c_1=1$} at the last two. This hidden information is always on the target site; the controls carry none.

\begin{table}[ht]
\centering\small
\caption{The two five-gate Toffoli constructions against the bounds: that of Ref.~\cite{Barenco1995} (\cref{sec:quantum}) and the 1-bit construction described below. Averages are over the 8 configuration inputs.}\label{tab:fivegate}
{\renewcommand{\arraystretch}{1.15}\begin{tabularx}{\textwidth}{>{\raggedright\arraybackslash}X>{\raggedright\arraybackslash}p{3.3cm}>{\raggedright\arraybackslash}p{3.3cm}>{\raggedright\arraybackslash}p{3.0cm}}
\hline
Quantity & Ref.~\cite{Barenco1995} & 1-bit construction & Bound \\
\hline\hline
Hidden information $\Lb^{(j)}$ at boundaries \mbox{$j=1,\dots,4$}, in bits & \mbox{$0.5,\,0.5,\,0.5,\,0.5$} & \mbox{$0.5,\,0.5,\,0,\,0$} & \\
\hline
Manifested hidden information $\bar M^{(j)}$, in bits & equal to $\Lb^{(j)}$ & equal to $\Lb^{(j)}$ & \mbox{$\le\Lb^{(j)}$} (\cref{prop:manifested}) \\
\hline
Local hidden information $\Lb_i^{(j)}$ for $(c_1,c_2,t)$, at boundaries where any is held & $(0,0,0.5)$ bit, so \mbox{$m_{\mathrm{eff}}=1$} & the same & \\
\hline
$\sum_j\sqrt{\kappa\,\Lb^{(j)}}$ & $1.67$ & $0.83$ & \mbox{$\ge 0.25$} (\cref{cor:toffoli}) \\
\hline
$\sum_j\sqrt{\kappa\,\bar M_{j\to j+1}}$, manifested by the next gate & $0.71$ & $0.83$ & \mbox{$\ge 0.25$} (\cref{cor:toffoli}) \\
\hline
Average success, complete registration at every boundary & $0.625$ (worst input $0.5$) & $0.5$ (every input) & \mbox{$\le 0.75$} (\cref{cor:threequarters}) \\
\hline
Failure when the target is registered with probability $p$ at one boundary, for the inputs carrying hidden information there & $p/2$ & $p/2$ & \mbox{$\le 0.589\,p$} (\cref{prop:damage}) \\
\hline
Effect of registering a control at any boundary & none & none & $0$, since \mbox{$L_i=0$} (\cref{prop:damage}) \\
\hline
\end{tabularx}}
\end{table}

\begin{figure}[!t]
\centering
\includegraphics[width=0.97\textwidth]{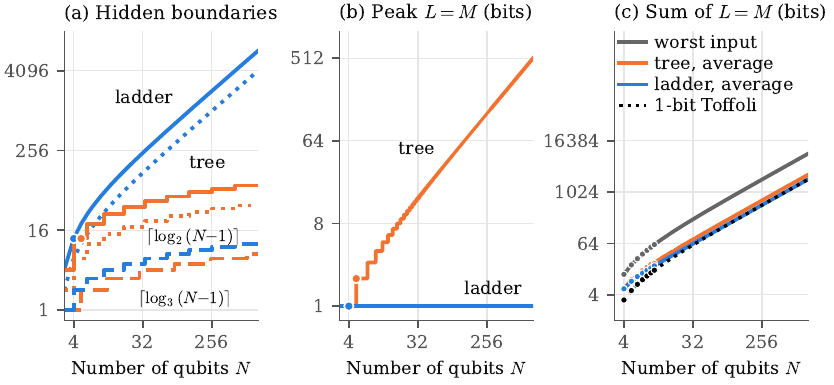}
\caption{Two constructions of $C^{N-1}X$ compared with \cref{prop:count}, with the Toffolis of Ref.~\cite{Barenco1995} (solid) and with the 1-bit Toffoli of \cref{sec:fivegate} (dotted). (a)~Hidden boundaries: the sequential ladder of Toffolis needs \mbox{$4(2N-5)$}, against the sequential lower bound \mbox{$\lceil\log_2(N-1)\rceil$} (blue, dashed); the parallel binary tree of Toffolis needs \mbox{$4(2\lceil\log_2(N-1)\rceil-1)$} hidden time boundaries, against the parallel lower bound \mbox{$\lceil\log_3(N-1)\rceil$} (orange, dashed). The 1-bit Toffoli halves both counts. (b)~Peak hidden information $L(\sigma_k^{(j)})$, equal to its manifested part $M^{(j)}(k)$, the same with either Toffoli: 1 bit for the ladder, \mbox{$\lfloor(N-1)/2\rfloor$} bits for the tree. (c)~Hidden information summed over boundaries, $\sum_jL(\sigma_k^{(j)})$, again equal to the manifested sum $\sum_jM^{(j)}(k)$ (\cref{prop:renyi}): \mbox{$4(2N-5)$} bits for the worst input in both constructions (gray), and its average over configuration inputs for the tree (orange) and the ladder (blue); with the 1-bit Toffoli, \mbox{$2N-5$} bits for every input in both constructions (black, dotted), close to the average for the ladder. Dots mark the cases checked exactly: in (a) and (b), the ladder at \mbox{$N=4$} and the tree at \mbox{$N=5$}; in (c), both constructions, with either Toffoli, for all inputs with \mbox{$N\le10$}.}\label{fig:scaling}
\end{figure}

\Cref{fig:failure} compares the failure caused by registration with the bounds. When only the target is registered, at one boundary, the failure reaches $85\%$ of the bound of \cref{prop:damage} for every $p$ (\cref{fig:failure}b). When all sites are registered at every boundary, the failure comes equally close to the bound of \cref{cor:every} for small $p$, but falls well below it for large $p$ (\cref{fig:failure}a). \Cref{cor:toffoli}, by contrast, is far from tight ($1.67$ against $0.25$, or $0.71$ for what the next gate manifests), because it adds up the effect of each boundary separately, which overcounts.

For configuration inputs, the controls carry no hidden information, so they can be registered without changing the outcome. In a larger computation, earlier operations can leave the controls carrying hidden information, which the gate then correlates with the target: with both controls prepared in $\ket{+}$, \mbox{$m_{\mathrm{eff}}=1.125$} during the gate and $1.41$ after it. Registering a control still leaves the statistics of the Toffoli's output configuration unchanged, but it destroys coherence that later gates may use: with Hadamards on the controls afterwards, registering $c_1$ after gate~2 changes the outcome by $0.25$ in total variation, within the bound of $0.59$ that \cref{prop:damage} sets from \mbox{$L_{c_1}=1$} bit. Read directly, the control's hidden information is latent, \mbox{$M_{c_1}=0$}; with the Hadamards, \mbox{$M_{c_1}=0.33$} bits are manifested, and the bound tightens to $0.34$ (\cref{fig:failure}c). The 1-bit construction gives the same values.

\paragraph{A construction with less hidden information.} The construction of Ref.~\cite{Barenco1995} is not the only one with five gates, and it does not carry the least hidden information: summed over its four boundaries, a configuration input carries between $0$ and $4$ bits (\cref{fig:heatmap}a). A numerical search for exact constructions with less hidden information found another five-gate Toffoli, which we then wrote in closed form: apply $H$ to $t$ if \mbox{$c_2=0$} and $S$ if \mbox{$c_2=1$}; then $H$ on $t$ followed by controlled-$Z$ on \mbox{$(c_1,t)$}; then controlled-$H$ (\mbox{$c_2\to t$}) followed by controlled-$S^\dagger$ on \mbox{$(c_2,t)$}; then controlled-$Z$ on \mbox{$(c_1,t)$}; and finally controlled-$S^\dagger$ on \mbox{$(c_1,c_2)$}. As in Refs.~\cite{Barenco1995,YuDuanYing2013}, any two-qubit unitary counts as one gate; the first and third gates are controlled gates up to a single-qubit gate on $t$. The first three gates implement Toffoli up to phases that depend on pairs of sites, and the controlled-$S^\dagger$ in the third gate and the last two gates remove them. In this construction every configuration input carries exactly 1 bit in total, on the target and at a single boundary: the first for \mbox{$c_2=0$}, the second for \mbox{$c_2=1$} (\cref{fig:heatmap}c). It is also manifested by the very next gate (\cref{fig:heatmap}d), so the two sums of \cref{cor:toffoli} coincide. In the construction of Ref.~\cite{Barenco1995}, the gates after boundaries 1 and 3 do not act on the target, and the gate after boundary 2 leaves it unchanged when \mbox{$c_1=c_2=1$}, so the hidden information held there is carried through without being manifested (\cref{fig:heatmap}b and \cref{tab:fivegate}).

\subsection{Scaling with \texorpdfstring{$N$}{N}}\label{sec:scaling}

With ancillas, $C^{N-1}X$ can be built as a ladder of Toffoli gates~\cite{Barenco1995}, each realized by the five-gate construction of that reference: Toffoli \mbox{$(c_1,c_2\to a_1)$}, Toffoli \mbox{$(a_1,c_3\to a_2)$}, \dots, Toffoli \mbox{$(a_{N-3},c_{N-1}\to t)$}, followed by the ancilla Toffolis in reverse order. Only one Toffoli runs at a time, so at every boundary at most the target of the running Toffoli carries hidden information: \mbox{$L(\sigma_k^{(j)})\le1$} bit for every input and every $N$. The method of \cref{cor:toffoli} cannot show growth either: it bounds a total-variation distance, which is at most $1$.

The same gate can be built as a binary tree, which runs Toffolis in parallel. The controls are grouped in pairs, and a Toffoli writes the AND of each pair onto a fresh ancilla. The ancillas are then paired in the same way, and so on, with any unpaired bit carried to the next level. When two bits remain, they control a last Toffoli that acts on $t$, and the ancilla Toffolis are then repeated level by level in reverse order. Toffolis of the same level act on disjoint sites and run at the same time. Like the ladder, the tree uses \mbox{$N-3$} ancillas and \mbox{$2N-5$} Toffolis, but it takes only \mbox{$2\lceil\log_2(N-1)\rceil-1$} rounds of them, and up to \mbox{$\lfloor(N-1)/2\rfloor$} targets can carry hidden information at once.

\Cref{fig:scaling} compares the two constructions with \cref{prop:count}. Both were checked exactly for small cases: the ladder for \mbox{$N=4$} (three controls, one ancilla, 15 gates) has 12 of 14 boundaries hidden and a peak of 1 bit; the tree for \mbox{$N=5$} (four controls, two ancillas, 15 layers) has 12 of 14 hidden and a peak of 2 bits. In the parallel model the bound is tight up to a constant, $\Theta(\log N)$ hidden time steps; in the sequential model there is a gap between \mbox{$\lceil\log_2(N-1)\rceil$} and the ladder's \mbox{$4(2N-5)$}. The two constructions trade time for amount: the ladder keeps the amount at 1 bit but needs about $8N$ hidden steps, while the tree needs about $8\log_2N$ hidden steps but holds up to \mbox{$(N-1)/2$} bits at once. The trade is in how the hidden information is spread over time, not in its total (\cref{fig:scaling}c). Summed over its four internal boundaries, the hidden information of such a five-gate Toffoli whose controls carry the values $(x,y)$ is \mbox{$2(x+y)$} bits. With \mbox{$2N-5$} Toffolis each, both constructions carry \mbox{$\sum_jL(\sigma_k^{(j)})=4(2N-5)$} bits for the worst input (all controls equal to $1$), and, averaged over configuration inputs, about $2N$ bits for the ladder and $2.6N$ bits for the tree. These totals were checked by exact simulation over all inputs for \mbox{$N\le10$}. They belong to the five-gate construction of Ref.~\cite{Barenco1995}, not to the Toffoli gate itself. Built from the 1-bit Toffoli of \cref{sec:fivegate}, both constructions carry \mbox{$\sum_jL(\sigma_k^{(j)})=2N-5$} bits for every configuration input and have half as many hidden boundaries, with the same peak (dotted lines in \cref{fig:scaling}; checked exactly for \mbox{$N\le10$}). In all these cases \mbox{$\sum_jM^{(j)}(k)=\sum_jL(\sigma_k^{(j)})$}, since the running targets are in equal superpositions. Searches from random and from perturbed starting circuits found no exact construction of $C^{N-1}X$ with a smaller worst-input total, for \mbox{$N\le5$}.

\begin{figure}[!ht]
\centering
\includegraphics[width=0.9\textwidth]{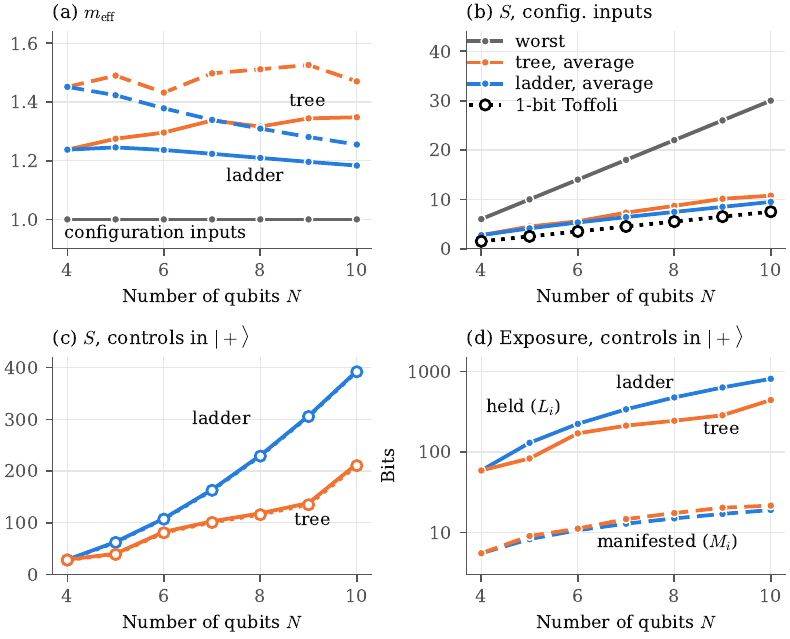}
\caption{Correlation number, first-order registration sensitivity $S$ and exposure of the ladder (blue) and the tree (orange), computed exactly for \mbox{$4\le N\le10$}, with the Toffolis of Ref.~\cite{Barenco1995} (filled circles) and, in (b) and (c), with the 1-bit Toffoli of \cref{sec:fivegate} (open circles, dotted). (a)~$m_{\mathrm{eff}}$ with the controls prepared in $\ket{+}$: its average over boundaries, weighted by $L$ (solid), and its largest value at any boundary (dashed). For configuration inputs, \mbox{$m_{\mathrm{eff}}=1$} at every hidden boundary (gray). (b)~$S$ for configuration inputs: the worst input, for which both constructions give \mbox{$S=4N-10$} (gray), and the average over inputs; with the 1-bit Toffoli, \mbox{$S=N-5/2$} for every input in both constructions (black). Here \mbox{$M_i=L_i$}, and $S$ is half the total exposure. (c)~$S$ with the controls prepared in $\ket{+}$; the two Toffolis differ by at most $4\%$. (d)~Total exposure with the controls prepared in $\ket{+}$: held, $\sum_j\sum_iL_i(\sigma^{(j)})$ (solid), and manifested when the output configuration is read directly, $\sum_j\sum_iM_i^{(j)}$ (dashed, logarithmic scale).}\label{fig:exposure}
\end{figure}

\paragraph{Registration sensitivity along the circuit.} We also computed the correlation number $m_{\mathrm{eff}}$ at every boundary, and the first-order sensitivity of each construction to registration, with the Toffolis built as in Ref.~\cite{Barenco1995} and, for comparison, with the 1-bit Toffoli of \cref{sec:fivegate}. With every site registered with probability $p$ at every boundary, the error is \mbox{$\varepsilon=Sp+O(p^2)$}, where $S$ sums, over boundaries $j$ and sites $i$, the error caused by completely registering site $i$ at boundary $j$ alone. For configuration inputs the error is the failure probability; with the controls prepared in $\ket{+}$, it is one minus the fidelity with the ideal output. \Cref{fig:exposure} gives the results for \mbox{$N\le10$}, computed exactly over all inputs.

Two features stand out. First, $m_{\mathrm{eff}}$ stays close to $1$ (\cref{fig:exposure}a): it never exceeds $1.53$, and its average decreases with $N$ for the ladder and rises only slightly, from $1.24$ to $1.35$, for the tree. The hidden information is thus carried almost site by site. Second, $S$ grows with $N$ regardless (\cref{fig:exposure}b,c). For configuration inputs it grows linearly, because each of the \mbox{$4(2N-5)$} exposures of a 1-bit target fails with probability $1/2$. For the ladder with superposed controls it grows roughly quadratically, because the \mbox{$N-1$} controls carry hidden information at every one of its ${\approx}\,8N$ steps; the tree, with fewer steps, grows more slowly. The limit therefore comes from the total exposure \mbox{$\sum_j\sum_iL_i^{(j)}=\sum_jm_{\mathrm{eff}}^{(j)}L^{(j)}$}, not from $m_{\mathrm{eff}}$. With \mbox{$p\approx\gamma_0\tau_g$} and a tolerated error $\varepsilon$, the worst configuration input limits an unprotected construction to \mbox{$4N-10\lesssim\varepsilon/(\gamma_0\tau_g)$}: for \mbox{$\gamma_0\tau_g=10^{-3}$} and \mbox{$\varepsilon=0.1$}, up to \mbox{$N=27$}, while the ladder with superposed controls allows only \mbox{$N=5$}. The 1-bit Toffoli of \cref{sec:fivegate} raises the limit for configuration inputs about fourfold. Each of its \mbox{$2N-5$} exposures of a 1-bit target fails with probability $1/2$, so \mbox{$S=N-5/2$} for every configuration input of both constructions, and the limit becomes \mbox{$N-5/2\lesssim\varepsilon/(\gamma_0\tau_g)$}: up to \mbox{$N=102$} for the same values. For superposed controls the limit stays at \mbox{$N=5$} for the ladder, because most of the exposure then comes from the controls, which carry hidden information at every step whichever Toffoli is used (\cref{fig:exposure}b,c). This limit concerns the fidelity of the output state, that is, an output on which later gates may act. If the output configuration is read directly instead, the hidden information of the controls and of the idle ancillas is latent, and only that of the running targets is manifested: the manifested exposure equals the average of $\sum_jM^{(j)}(k)$ over configuration inputs. For the ladder at \mbox{$N=10$}, $811$ bits of exposure are held but only $19$ are manifested (\cref{fig:exposure}d). For the worst configuration input, the first-order term of \cref{eq:every}, evaluated with that input's local hidden information, exceeds the exact $S$ by only about 18\%. For configuration inputs, \cref{prop:renyi} gives $S$ in closed form, \mbox{$S=\sum_j\sum_i2\pi_i(1-\pi_i)$} with $\pi_i$ the probability that site $i$ has the value $1$ at boundary $j$, without following the rest of the circuit. Since \mbox{$4\pi_i(1-\pi_i)\le H(\pi_i)$}, also \mbox{$S\le\frac12\sum_j\sum_iL_i(\sigma_k^{(j)})$}, half the total exposure, with equality for the ladder and the tree with either Toffoli. These limits hold for these constructions; a general one would need a lower bound on the damage registration does, together with the conjecture of \cref{sec:discussion}.

% ===========================================================================
\section{The dictionary of classical simulability}\label{app:dictionary}

The tables below list the classes of \cref{sec:dictionary} and their restrictions on hidden information.

\subsection{Efficiently simulable classes (theorems)}\label{app:simulable}

\begin{table}[H]
\centering\footnotesize
\caption{Efficiently simulable classes and the corresponding restriction on hidden information.}\label{tab:simulable}
{\renewcommand{\arraystretch}{1.15}\begin{tabularx}{\textwidth}{>{\raggedright\arraybackslash}p{6.6cm}>{\raggedright\arraybackslash}X>{\raggedright\arraybackslash}p{1.7cm}}
\hline
Class of dynamics & Restriction on hidden information & References \\
\hline\hline
Registered after every gate & None remains: \mbox{$L=0$} at each step, so the process is a divisible two-body stochastic circuit & \cite[Theorem~1]{P} \\
\hline
Product (unentangled) dynamics & Hidden information on each site separately; no correlation between sites & Elementary \\
\hline
Clifford circuits from configurations & Supported on an affine subspace over $\Ft$, with phases given by a quadratic form; held and manifested hidden information come in whole bits (\cref{prop:clifford}) & \cite{Gottesman1998,AaronsonGottesman2004,DehaeneDeMoor2003} \\
\hline
Clifford plus $O(\log N)$ non-Clifford gates & Few non-affine phases; cost grows exponentially in their number & \cite{BravyiGosset2016} \\
\hline
Matchgate (free-fermion) circuits, with gates only between neighboring qubits on a line & Gaussian structure in the fermionic modes (via Jordan--Wigner) & \cite{Valiant2002,TerhalDiVincenzo2002,Knill2001,JozsaMiyake2008} \\
\hline
Bounded entanglement & Correlations limited across every cut (bounded bond dimension) & \cite{Vidal2003,JozsaLinden2003} \\
\hline
Noisy circuits: general ones above a constant noise rate; random ones at any constant noise rate, if their output anticoncentrates & Registration erodes hidden information faster than gates build it & \cite{AharonovBenOr1996,Aharonov2023} \\
\hline
\end{tabularx}}
\end{table}

\subsection{Hardness results}\label{app:hard}

\begin{table}[H]
\centering\footnotesize
\caption{Hardness results and the character of the hidden information involved.}\label{tab:hard}
{\renewcommand{\arraystretch}{1.15}\begin{tabularx}{\textwidth}{>{\raggedright\arraybackslash}p{3.4cm}>{\raggedright\arraybackslash}X>{\raggedright\arraybackslash}X>{\raggedright\arraybackslash}p{1.75cm}}
\hline
Class of dynamics & Hidden-information character & Status & References \\
\hline\hline
Constant-depth 2D Clifford circuits & Clifford (affine) hidden information spread faster than a classical light cone allows & Unconditional, but only against constant-depth bounded fan-in classical circuits & \cite{BGK2018} \\
\hline
IQP circuits & Non-affine phases between two Hadamard layers & Exact sampling hard unless the polynomial hierarchy collapses; approximate case conjectural & \cite{BremnerJozsaShepherd2011} \\
\hline
Boson sampling & Non-Gaussian bosonic interference (configurations are occupation numbers) & Conditional on complexity conjectures & \cite{AaronsonArkhipov2011} \\
\hline
Random circuit sampling (noiseless) & Generic, non-affine, highly correlated & Conditional on complexity conjectures & \cite{Boixo2018,Bouland2019} \\
\hline
Universal quantum computation & Unrestricted & Believed hard (e.g.\ factoring), but an efficient classical algorithm has not been ruled out & \cite{Shor1994} \\
\hline
\end{tabularx}}
\end{table}

\end{appendices}

% All entries below except [P] were written from memory and must be checked.


\begin{thebibliography}{99}

\bibitem{Deutsch1985}
D.~Deutsch,
\emph{Quantum theory, the Church--Turing principle and the universal quantum computer},
\href{https://doi.org/10.1098/rspa.1985.0070}{Proc.\ R.\ Soc.\ A \textbf{400}, 97 (1985)}.

\bibitem{Cleve1998}
R.~Cleve, A.~Ekert, C.~Macchiavello and M.~Mosca,
\emph{Quantum algorithms revisited},
\href{https://doi.org/10.1098/rspa.1998.0164}{Proc.\ R.\ Soc.\ A \textbf{454}, 339 (1998)}.

\bibitem{JozsaLinden2003}
R.~Jozsa and N.~Linden,
\emph{On the role of entanglement in quantum-computational speed-up},
\href{https://doi.org/10.1098/rspa.2002.1097}{Proc.\ R.\ Soc.\ A \textbf{459}, 2011 (2003)}.

\bibitem{Vidal2003}
G.~Vidal,
\emph{Efficient classical simulation of slightly entangled quantum computations},
\href{https://doi.org/10.1103/PhysRevLett.91.147902}{Phys.\ Rev.\ Lett.\ \textbf{91}, 147902 (2003)}.

\bibitem{Gottesman1998}
D.~Gottesman,
\emph{The Heisenberg representation of quantum computers},
\href{https://arxiv.org/abs/quant-ph/9807006}{arXiv:quant-ph/9807006} (1998).

\bibitem{BravyiKitaev2005}
S.~Bravyi and A.~Kitaev,
\emph{Universal quantum computation with ideal Clifford gates and noisy ancillas},
\href{https://doi.org/10.1103/PhysRevA.71.022316}{Phys.\ Rev.\ A \textbf{71}, 022316 (2005)}.

\bibitem{Howard2014}
M.~Howard, J.~Wallman, V.~Veitch and J.~Emerson,
\emph{Contextuality supplies the `magic' for quantum computation},
\href{https://doi.org/10.1038/nature13460}{Nature \textbf{510}, 351 (2014)}.

\bibitem{Thio2026}
J.~J. Thio, S.~Yang, N.~Yunger Halpern, S.~De~Bi\`evre, C.~H.~W. Barnes and D.~R.~M. Arvidsson-Shukur,
\emph{Kirkwood--Dirac nonpositivity is a necessary resource for quantum computing},
\href{https://doi.org/10.1103/x819-898d}{Phys.\ Rev.\ Lett.\ \textbf{137}, 080601 (2026)}.

\bibitem{Barandes2023}
J.~A. Barandes,
\emph{The Stochastic-Quantum Correspondence},
\href{https://arxiv.org/abs/2302.10778}{arXiv:2302.10778} (2023).

\bibitem{Barandes2023b}
J.~A. Barandes,
\emph{The Stochastic-Quantum Theorem},
\href{https://arxiv.org/abs/2309.03085}{arXiv:2309.03085} (2023).

\bibitem{P}
E.~Poem-Kalogerakis,
\emph{Hidden information in indivisible stochastic processes: a bound on indivisibility and a limit on redundant exposure},
\href{https://arxiv.org/abs/2612.14608}{arXiv:2612.14608} (2026).

\bibitem{Baumgratz2014}
T.~Baumgratz, M.~Cramer and M.~B. Plenio,
\emph{Quantifying coherence},
\href{https://doi.org/10.1103/PhysRevLett.113.140401}{Phys.\ Rev.\ Lett.\ \textbf{113}, 140401 (2014)}.

\bibitem{DeutschJozsa1992}
D.~Deutsch and R.~Jozsa,
\emph{Rapid solution of problems by quantum computation},
\href{https://doi.org/10.1098/rspa.1992.0167}{Proc.\ R.\ Soc.\ A \textbf{439}, 553 (1992)}.

\bibitem{AaronsonGottesman2004}
S.~Aaronson and D.~Gottesman,
\emph{Improved simulation of stabilizer circuits},
\href{https://doi.org/10.1103/PhysRevA.70.052328}{Phys.\ Rev.\ A \textbf{70}, 052328 (2004)}.

\bibitem{DehaeneDeMoor2003}
J.~Dehaene and B.~De~Moor,
\emph{Clifford group, stabilizer states, and linear and quadratic operations over GF(2)},
\href{https://doi.org/10.1103/PhysRevA.68.042318}{Phys.\ Rev.\ A \textbf{68}, 042318 (2003)}.

\bibitem{BravyiGosset2016}
S.~Bravyi and D.~Gosset,
\emph{Improved classical simulation of quantum circuits dominated by Clifford gates},
\href{https://doi.org/10.1103/PhysRevLett.116.250501}{Phys.\ Rev.\ Lett.\ \textbf{116}, 250501 (2016)}.

\bibitem{Valiant2002}
L.~G. Valiant,
\emph{Quantum circuits that can be simulated classically in polynomial time},
\href{https://doi.org/10.1137/S0097539700377025}{SIAM J.\ Comput.\ \textbf{31}, 1229 (2002)}.

\bibitem{TerhalDiVincenzo2002}
B.~M. Terhal and D.~P. DiVincenzo,
\emph{Classical simulation of noninteracting-fermion quantum circuits},
\href{https://doi.org/10.1103/PhysRevA.65.032325}{Phys.\ Rev.\ A \textbf{65}, 032325 (2002)}.

\bibitem{Knill2001}
E.~Knill,
\emph{Fermionic linear optics and matchgates},
\href{https://arxiv.org/abs/quant-ph/0108033}{arXiv:quant-ph/0108033} (2001).

\bibitem{JozsaMiyake2008}
R.~Jozsa and A.~Miyake,
\emph{Matchgates and classical simulation of quantum circuits},
\href{https://doi.org/10.1098/rspa.2008.0189}{Proc.\ R.\ Soc.\ A \textbf{464}, 3089 (2008)}.

\bibitem{AharonovBenOr1996}
D.~Aharonov and M.~Ben-Or,
\emph{Polynomial simulations of decohered quantum computers},
\href{https://doi.org/10.1109/SFCS.1996.548463}{in Proc.\ 37th IEEE Symposium on Foundations of Computer Science (FOCS), 46 (1996)}.

\bibitem{Aharonov2023}
D.~Aharonov, X.~Gao, Z.~Landau, Y.~Liu and U.~Vazirani,
\emph{A polynomial-time classical algorithm for noisy random circuit sampling},
\href{https://doi.org/10.1145/3564246.3585234}{in Proc.\ 55th ACM Symposium on Theory of Computing (STOC), 945 (2023)}.

\bibitem{KimHumbleKais2026}
M.~Kim, T.~Humble and S.~Kais,
\emph{Predictive structure behind rare outcomes in random quantum circuits},
\href{https://arxiv.org/abs/2609.17482}{arXiv:2609.17482} (2026).

\bibitem{BremnerJozsaShepherd2011}
M.~J. Bremner, R.~Jozsa and D.~J. Shepherd,
\emph{Classical simulation of commuting quantum computations implies collapse of the polynomial hierarchy},
\href{https://doi.org/10.1098/rspa.2010.0301}{Proc.\ R.\ Soc.\ A \textbf{467}, 459 (2011)}.

\bibitem{Grover1996}
L.~K. Grover,
\emph{A fast quantum mechanical algorithm for database search},
\href{https://doi.org/10.1145/237814.237866}{in Proc.\ 28th ACM Symposium on Theory of Computing (STOC), 212 (1996)}.

\bibitem{BBBV1997}
C.~H. Bennett, E.~Bernstein, G.~Brassard and U.~Vazirani,
\emph{Strengths and weaknesses of quantum computing},
\href{https://doi.org/10.1137/S0097539796300933}{SIAM J.\ Comput.\ \textbf{26}, 1510 (1997)}.

\bibitem{AaronsonBKRT2021}
S.~Aaronson, S.~Ben-David, R.~Kothari, S.~Rao and A.~Tal,
\emph{Degree vs.\ approximate degree and quantum implications of Huang's sensitivity theorem},
\href{https://doi.org/10.1145/3406325.3451047}{in Proc.\ 53rd ACM Symposium on Theory of Computing (STOC), 1330 (2021)}.

\bibitem{OpenAI2026}
OpenAI,
\emph{A nearly quartic separation between randomized and quantum query complexity},
\href{https://github.com/openai/math/blob/main/preprints/A-Nearly-Quartic-Separation-Between-Randomized-and-Quantum-Query-Complexity-October-5-2026/quartic-query-separation.pdf}{preprint, GitHub} (October 5, 2026).

\bibitem{Simon1997}
D.~R. Simon,
\emph{On the power of quantum computation},
\href{https://doi.org/10.1137/S0097539796298637}{SIAM J.\ Comput.\ \textbf{26}, 1474 (1997)}.

\bibitem{Shor1994}
P.~W. Shor,
\emph{Algorithms for quantum computation: discrete logarithms and factoring},
\href{https://doi.org/10.1109/SFCS.1994.365700}{in Proc.\ 35th IEEE Symposium on Foundations of Computer Science (FOCS), 124 (1994)}.

\bibitem{Aaronson2002}
S.~Aaronson,
\emph{Quantum computing and dynamical quantum models},
\href{https://arxiv.org/abs/quant-ph/0205059}{arXiv:quant-ph/0205059} (2002).

\bibitem{Aaronson2005}
S.~Aaronson,
\emph{Quantum computing and hidden variables},
\href{https://doi.org/10.1103/PhysRevA.71.032325}{Phys.\ Rev.\ A \textbf{71}, 032325 (2005)}.

\bibitem{Onggadinata2026}
K.~Onggadinata, A.~Maity, Z.~Jia, J.~F. Kam, F.~C. Binder, K.~Modi and T.~S. Koh,
\emph{Quantum stochastic processes with Kirkwood--Dirac quasiprobabilities: nonclassicality, non-Markovianity, simulation and quantum computing advantage},
\href{https://arxiv.org/abs/2612.36313}{arXiv:2612.36313} (2026).

\bibitem{Toffoli1980}
T.~Toffoli,
\emph{Reversible computing},
\href{https://doi.org/10.1007/3-540-10003-2_104}{in Automata, Languages and Programming (ICALP 1980), Lecture Notes in Computer Science \textbf{85}, 632--644 (1980)}.

\bibitem{Barenco1995}
A.~Barenco, C.~H. Bennett, R.~Cleve, D.~P. DiVincenzo, N.~Margolus, P.~Shor, T.~Sleator, J.~A. Smolin and H.~Weinfurter,
\emph{Elementary gates for quantum computation},
\href{https://doi.org/10.1103/PhysRevA.52.3457}{Phys.\ Rev.\ A \textbf{52}, 3457 (1995)}.

\bibitem{AaronsonGrierSchaeffer2017}
S.~Aaronson, D.~Grier and L.~Schaeffer,
\emph{The classification of reversible bit operations},
\href{https://doi.org/10.4230/LIPIcs.ITCS.2017.23}{in 8th Innovations in Theoretical Computer Science Conference (ITCS 2017), LIPIcs \textbf{67}, 23:1--23:34 (2017)}; \href{https://arxiv.org/abs/1504.05155}{arXiv:1504.05155}.

\bibitem{YuDuanYing2013}
N.~Yu, R.~Duan and M.~Ying,
\emph{Five two-qubit gates are necessary for implementing the Toffoli gate},
\href{https://doi.org/10.1103/PhysRevA.88.010304}{Phys.\ Rev.\ A \textbf{88}, 010304(R) (2013)}.

\bibitem{HoyerSpalek2005}
P.~H{\o}yer and R.~{\v{S}}palek,
\emph{Quantum fan-out is powerful},
\href{https://doi.org/10.4086/toc.2005.v001a005}{Theory of Computing \textbf{1}, 81--103 (2005)}.

\bibitem{BoyarPeraltaPochuev2000}
J.~Boyar, R.~Peralta and D.~Pochuev,
\emph{On the multiplicative complexity of Boolean functions over the basis \mbox{$(\wedge,\oplus,1)$}},
\href{https://doi.org/10.1016/S0304-3975(99)00182-6}{Theor.\ Comput.\ Sci.\ \textbf{235}, 43 (2000)}.

\bibitem{Stahlke2014}
D.~Stahlke,
\emph{Quantum interference as a resource for quantum speedup},
\href{https://doi.org/10.1103/PhysRevA.90.022302}{Phys.\ Rev.\ A \textbf{90}, 022302 (2014)}.

\bibitem{WocjanJanzingBeth2003}
P.~Wocjan, D.~Janzing and T.~Beth,
\emph{Two QCMA-complete problems},
\href{https://arxiv.org/abs/quant-ph/0305090}{arXiv:quant-ph/0305090} (2003).

\bibitem{JanzingWocjanBeth2003}
D.~Janzing, P.~Wocjan and T.~Beth,
\emph{``Identity check'' is QMA-complete},
\href{https://arxiv.org/abs/quant-ph/0305050}{arXiv:quant-ph/0305050} (2003).

\bibitem{Beverland2020}
M.~Beverland, E.~Campbell, M.~Howard and V.~Kliuchnikov,
\emph{Lower bounds on the non-Clifford resources for quantum computations},
\href{https://doi.org/10.1088/2058-9565/ab8963}{Quantum Sci.\ Technol.\ \textbf{5}, 035009 (2020)}.

\bibitem{Bu2024}
K.~Bu, R.~J. Garcia, A.~Jaffe, D.~E. Koh and L.~Li,
\emph{Complexity of quantum circuits via sensitivity, magic, and coherence},
\href{https://doi.org/10.1007/s00220-024-05030-6}{Commun.\ Math.\ Phys.\ \textbf{405}, 161 (2024)}.

\bibitem{Razborov1987}
A.~A. Razborov,
\emph{Lower bounds on the size of bounded depth circuits over a complete basis with logical addition},
\href{https://doi.org/10.1007/BF01137685}{Math.\ Notes Acad.\ Sci.\ USSR \textbf{41}, 333 (1987)}.

\bibitem{Smolensky1987}
R.~Smolensky,
\emph{Algebraic methods in the theory of lower bounds for Boolean circuit complexity},
\href{https://doi.org/10.1145/28395.28404}{in Proc.\ 19th ACM Symposium on Theory of Computing (STOC), 77 (1987)}.

\bibitem{HiaiOhyaTsukada1981}
F.~Hiai, M.~Ohya and M.~Tsukada,
\emph{Sufficiency, KMS condition and relative entropy in von Neumann algebras},
\href{https://doi.org/10.2140/pjm.1981.96.99}{Pacific J.\ Math.\ \textbf{96}, 99 (1981)}.

\bibitem{Birkhoff1946}
G.~Birkhoff,
\emph{Tres observaciones sobre el \'algebra lineal},
Univ.\ Nac.\ Tucum\'an Rev.\ Ser.\ A \textbf{5}, 147 (1946).

\bibitem{BGK2018}
S.~Bravyi, D.~Gosset and R.~K\"onig,
\emph{Quantum advantage with shallow circuits},
\href{https://doi.org/10.1126/science.aar3106}{Science \textbf{362}, 308 (2018)}.

\bibitem{AaronsonArkhipov2011}
S.~Aaronson and A.~Arkhipov,
\emph{The computational complexity of linear optics},
\href{https://doi.org/10.1145/1993636.1993682}{in Proc.\ 43rd ACM Symposium on Theory of Computing (STOC), 333 (2011)}.

\bibitem{Boixo2018}
S.~Boixo \emph{et al.},
\emph{Characterizing quantum supremacy in near-term devices},
\href{https://doi.org/10.1038/s41567-018-0124-x}{Nature Phys.\ \textbf{14}, 595 (2018)}.

\bibitem{Bouland2019}
A.~Bouland, B.~Fefferman, C.~Nirkhe and U.~Vazirani,
\emph{On the complexity and verification of quantum random circuit sampling},
\href{https://doi.org/10.1038/s41567-018-0318-2}{Nature Phys.\ \textbf{15}, 159 (2019)}.
\end{thebibliography}
\end{document}